\documentclass[10pt, aps,prc,twocolumn,superscriptaddress,preprintnumbers,
amsmath, 
floatfix,
longbibliography,
nofootinbib
]{revtex4-1}
\usepackage[T1]{fontenc}
\usepackage[utf8x]{inputenc} 
\usepackage{adjustbox}          
\usepackage[caption=false]{subfig}
\usepackage{url}
\usepackage{color}
\usepackage{float}
\usepackage[pdftex,colorlinks=true, linkcolor = blue, citecolor=blue,urlcolor=blue, bookmarksnumbered=true, bookmarksopen=true]{hyperref}
\usepackage{longtable}
\usepackage{amsfonts}
\usepackage{dsfont}
\usepackage{wrapfig,bm} 
\usepackage[normalem]{ulem}

\usepackage{graphicx} 
\usepackage{xcolor}
\usepackage{url}
\usepackage{hyperref}
\usepackage{mathtools}
\usepackage{units}
\usepackage{amscd}
\usepackage{amsfonts}
\usepackage{amsmath}
\usepackage{amssymb}
\usepackage{amsthm}
\usepackage{cases}		 
\usepackage{cutwin}
\usepackage{enumerate}
\usepackage{ifthen}
\usepackage{lipsum}
\usepackage{mathrsfs}	
\usepackage{multimedia}
\usepackage{wrapfig}
\usepackage{gensymb}
\usepackage{amssymb}
\usepackage{listings}
\usepackage{comment}

\begin{document}
\title{A Tour of Nuclear Density Functional Theory: Foundations and Frontiers}

\author{Matthew Kafker}
\email{mmkafker.physics@gmail.com}
\affiliation{Cyclotron Institute, Texas A\&M University,
College Station, Texas 77843, USA}
\affiliation{Department of Physics, University of Washington,
Seattle, Washington 98195, USA}
\author{Ryan A. Corbin}
\email{ryanacorbin@gmail.com}
\affiliation{Independent Researcher}
\date{\today}

\begin{abstract}
    We present a pedagogical survey of nuclear density
    functional theory, emphasizing the physical ideas
    underlying the theory and its application to the
    structure and dynamics of atomic nuclei.  
    Beginning with the Gross-Pitaevskii
    equation describing Bose-Einstein condensates, we
    introduce the nonlinear Schr\"{o}dinger equations
    characteristic of mean field theories of interacting
    quantum systems. We then turn to fermionic systems, introducing Hartree-Fock theory and its extension to nuclear density functional theory. 
    To illustrate both the capabilities and limitations of
    these methods and several characteristic features of
    nuclear structure and dynamics, we undertake a series
    of numerical investigations using \texttt{nedf-py},
    a GPU-accelerated Python package developed for this work. These investigations
    include a study of the convergence properties of the
    Hartree-Fock method across more than 3,000 nuclei,
    as well as simulations of nuclear collective motion
    and low-energy heavy-ion collisions.
    Finally, we consider extensions beyond Hartree-Fock
    theory, introducing the physics of fermionic
    superfluidity and discussing recent advances in the
    microscopic description of nuclear fission and compound
    nucleus formation. These examples illustrate how the theoretical foundations developed here connect to the frontiers of contemporary nuclear many-body physics. The calculations discussed in this paper range from
    those performed on a single desktop GPU to those
    utilizing some of the world's largest supercomputers.
\end{abstract}

\maketitle
\setcounter{tocdepth}{2}

\begingroup
\makeatletter
\def\l@f@section{\addvspace{2pt}}
\makeatother
\tableofcontents
\endgroup

\section{Introduction}
The theoretical description of interacting quantum
many-body systems is one of the central problems of
modern physics. It underlies our understanding of the
properties of atoms, molecules, materials, and atomic
nuclei, as well as the physics of macroscopic quantum
phenomena such as superconductivity, superfluidity,
and Bose-Einstein condensation. 

The study of quantum many-body physics has traditionally
required both a substantial theoretical background and
access to considerable computational resources. However,
advances in computational hardware and the availability
of modern numerical libraries have made these
systems significantly more accessible. As we shall
demonstrate in this paper, the structure and dynamics
of systems containing hundreds of interacting quantum
particles can now be investigated numerically on a
personal computer using theoretical methods which are
natural extensions of those encountered in an
undergraduate course in quantum mechanics.

Nuclear density functional theory provides a particularly
interesting setting in which to explore these ideas~\cite{Bender:2003,Nakatsukasa:2016,Schunck:2019}.
The theory admits comparatively straightforward numerical
implementations, but also forms the basis of some of the
most computationally demanding simulations in contemporary
physics. Despite the enormous range of computational
scales involved, these calculations share much of the
same theoretical foundation, which we introduce in this
paper. We make no attempt to provide a comprehensive
review of the literature here, but we include references to
more detailed theoretical treatments and examples of
contemporary research for those interested in exploring
the subject further.

Our approach is to introduce the theoretical methods
in conjunction with numerical examples of the kinds
of physics they can describe. We begin by outlining
the quantum many-body problem and introducing the
variational principle as a means of obtaining approximate
solutions. We illustrate these ideas in the relatively
simple case of a Bose-Einstein condensate before
considering the additional complications that arise
in the treatment of interacting fermions. This
discussion forms the basis for our subsequent treatment
of the atomic nucleus within the framework of nuclear
density functional theory.

To facilitate our investigations of nuclear structure
and dynamics, we have developed a GPU-accelerated Python
package, \texttt{nedf-py}~\cite{Corbin:nedf-py}. Our study
of nuclear structure emphasizes the relationship between
nuclear shell structure and the convergence properties
of the self-consistent Hartree-Fock equations across a wide range of nuclei. We then
turn to nuclear dynamics, using time-dependent
Hartree-Fock theory to explore collective nuclear
excitations and low-energy heavy-ion collisions.
These examples are intended to illustrate both the
physical content of the theory and the kinds of
numerical investigations that can be undertaken
with the accompanying software.

In the final portion of the paper, we consider two
examples of nuclear phenomena whose realistic microscopic
description requires going beyond pure Hartree-Fock
theory: nuclear fission and compound nucleus formation.
These examples motivate the introduction of more
sophisticated theoretical methods and provide a glimpse
of contemporary research in nuclear many-body physics.

\section{The Quantum Many-Body Problem}\label{sec:QMB}

The starting point for determining the behavior of a many-particle system is to write down its Hamiltonian, which for a system of many particles might take the form

\begin{gather}
\hat{H}=\sum_i\hat{T}_i+\sum_{i<j}\hat{V}^{(2)}_{i,j}+\sum_{i<j<k}\hat{V}^{(3)}_{i,j,k}+\cdots\label{eq:Ham}
\end{gather}
where the $\hat{T}_i$ refer to contributions to the energy involving only one particle at a time, for example the kinetic energy of the particles, $\frac{\hat{\textbf{p}}_i^2}{2m}$, as well as any applied external potential, $V^\text{ext}(\textbf{r}_i)$. The other terms refer to contributions to the energy involving two- and three-particle interactions, as well as higher order interactions if the problem demands it. A common two-particle interaction term is the electrostatic interaction between particles $V^{(2)}(\textbf{r}_i,\textbf{r}_j)=\frac{q_iq_j}{\vert\textbf{r}_i-\textbf{r}_j\vert}$. The task is then to diagonalize this Hamiltonian, obtaining
the ground state and possibly also excited states. There is,
however, a serious difficulty. The computational resources
required to represent a general many-body wave function grow extremely rapidly with the number of particles, making the direct solution of the Schrödinger equation
intractable for most systems of physical interest. An approximate approach must therefore be taken.

The variational principle is one of the principal tools
of quantum many-body theory and forms the basis of the
theoretical methods discussed in this paper~\cite{ring2004nuclear}. For any normalized many-body wave function $\Phi$, the
expectation value of the Hamiltonian constitutes an upper
bound on the true ground state energy of the system,
\begin{gather}
    E[\Phi]=\langle\Phi\vert\hat{H}\vert\Phi\rangle
    \geq E_0.
\end{gather}
The idea of the variational principle is then to assume some functional form for the
many-body wave function,
$\Phi(\textbf{r}_1,\ldots,\textbf{r}_N)$, where $\mathbf{r}_i$ denotes the spatial coordinate of particle $i$,
typically in terms of a set of single-particle wave
functions, and to minimize the energy with respect to
these single-particle wave functions, while also accounting for their normalization and orthogonality. 

In the case of interacting quantum systems, this procedure
generally yields a nonlinear Schr\"{o}dinger equation (NSE),
or a system of coupled NSEs,
for the single-particle wave functions~\cite{Pitaevskii2016,Pethick:2008,bulgacLISE}.
In these equations, each particle experiences an effective
potential, known as a mean field potential, which accounts
for the average effect of its interactions with the other
particles in the system. Unlike an externally imposed
potential, the mean field itself depends upon the
single-particle wave functions, giving rise to terms
in the Schr\"{o}dinger equations which are nonlinear
in the wave functions. The problem is therefore one
of self-consistency: we must find a set of wave functions
which generate a mean field for which they are themselves
solutions of the Schr\"{o}dinger equation.

The corresponding time-dependent equations of motion can be
obtained heuristically by replacing the energy eigenvalue
in the stationary Schr\"{o}dinger equations with the
operator $i\hbar\partial/\partial t$, although more formally
these equations follow from a time-dependent variational
principle, in which the action, rather than the energy,
is required to be stationary~\cite{Negele:1982,Nakatsukasa:2016}.
We shall first illustrate these ideas by considering a
particularly simple example of an interacting quantum
many-body system.

\section{An Illustrative Example: Bose-Einstein Condensation}
One of the simplest examples of coordinated collective quantum mechanical
behavior in a many-body system is the phenomenon of
Bose-Einstein condensation (BEC)~\cite{Pitaevskii2016,Pethick:2008}: upon sufficient cooling,
a system of bosons can undergo a transition in which one
single-particle quantum state becomes 
occupied by a macroscopic number of particles. We assume here a perfect condensate, in which
all $N$ particles occupy the same single-particle state
$\phi(\textbf{r})$, which is normalized to unity. In this case, the many-body
wave function takes on the particularly simple condensate form,
\begin{gather}   
\Phi(\textbf{r}_1,\ldots,\textbf{r}_N)
 =\phi(\textbf{r}_1)\phi(\textbf{r}_2)
    \cdots\phi(\textbf{r}_N),\label{eq:condensate}
\end{gather}
where we have neglected the spin degrees of freedom
of the particles. 
We will further suppose that the interaction between
the particles in the condensate takes the form of a
contact interaction, characterized by a coupling
constant $g$, which in practice serves as a good
approximation for many experimental Bose-Einstein
condensates~\cite{Pitaevskii2016,Pethick:2008}.

It is convenient to introduce the order parameter
for Bose-Einstein condensation, which in the case
of a perfect condensate is given by
\begin{gather}
    \psi(\textbf{r})\equiv\sqrt{N}\phi(\textbf{r}),\label{eq:GPEOP}
\end{gather}
such that the number density of the particles in the BEC is
given by $|\psi(\textbf{r})|^2$. The quantity $\psi(\textbf{r})$ is an order parameter
in the sense that it takes on nonzero values when a
single-particle state is macroscopically occupied,
and it is taken to vanish in the absence of Bose-Einstein condensation. In the limit of a
large number of particles, the energy of the system
can be expressed as a functional of the order parameter,
\begin{gather}
    E[\psi]=\int d^3r\left[
    -\frac{\hbar^2}{2m}\psi^*(\textbf{r})
    \nabla^2\psi(\textbf{r})
    +\frac{g}{2}|\psi(\textbf{r})|^4
    \right].\label{eq:gpefunctional}
\end{gather}
Upon application of the variational principle, one
obtains the stationary Gross-Pitaevskii equation (GPE), which is the nonlinear Schr\"{o}dinger equation governing the order parameter,
\begin{gather}
    -\frac{\hbar^2}{2m}\nabla^2\psi(\textbf{r})
    +g|\psi(\textbf{r})|^2\psi(\textbf{r})
    =\mu\psi(\textbf{r}),\label{eq:GPE}
\end{gather}
where $\mu$ is the chemical potential of the system.
The time-dependent GPE is given by
\begin{gather}
    i\hbar\frac{\partial\psi(\mathbf{r},t)}{\partial t}=-\frac{\hbar^2}{2m}\nabla^2\psi(\mathbf{r},t)
    +g|\psi(\mathbf{r},t)|^2\psi(\mathbf{r},t).\label{eq:TDGPE}
\end{gather}
One can add an external potential to Eqs.~\eqref{eq:GPE} and~\eqref{eq:TDGPE} in the usual way.

The GPE provides a particularly simple illustration
of the NSEs discussed above, in that the
effective potential experienced by each particle is
proportional to the number density of the particles,
$|\psi(\textbf{r})|^2$. In practice, such nonlinear
eigenvalue problems can be solved iteratively,
beginning from an initial guess for the wave function,
constructing the corresponding potential, and
repeatedly updating the solution until self-consistency
is achieved~\cite{bulgacLISE}. This basic conceptual and numerical
structure will reappear below in a more complicated
form for fermionic systems and ultimately for atomic
nuclei.

\begin{figure*}[t]
\begin{center}
\includegraphics[width=\textwidth]{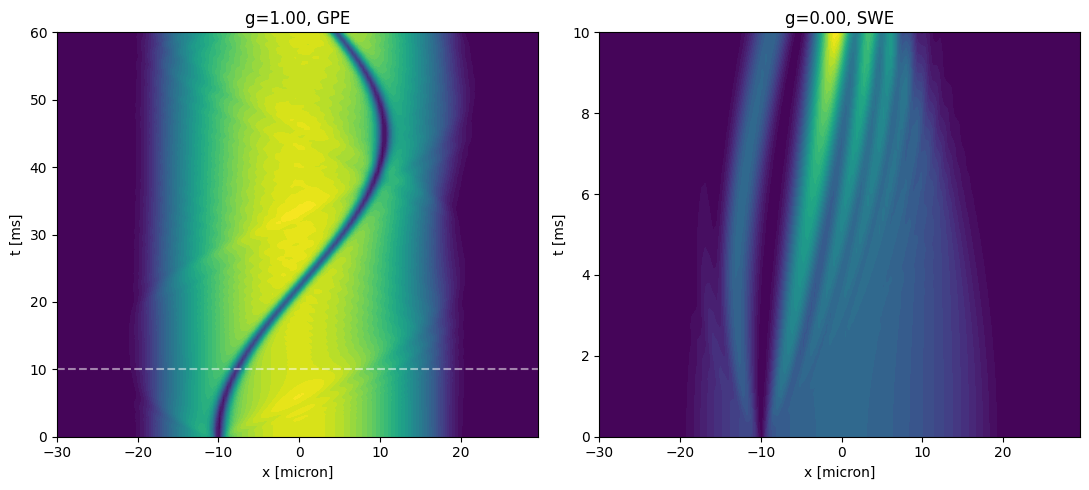}
\end{center}
\caption{Left: A Bose-Einstein condensate in a one-dimensional harmonic
trap, initially prepared with a dark soliton by applying
a hyperbolic-tangent perturbation to its order parameter, see discussion in the main text.
The order parameter changes sign across the soliton,
corresponding to a phase jump of $\pi$ and a localized
depletion of the number density. Under evolution
according to the GPE, the soliton remains a long-lived
structure, oscillating back and forth in the trap.
Right: The same initial condition evolved under the
non-interacting Schr\"{o}dinger equation, in which the
localized structure rapidly disperses.
\label{fig:soliton}}
\end{figure*}

As a simple illustration of the richer phenomenology that can emerge in interacting nonlinear quantum systems, consider Fig.~\ref{fig:soliton}, which shows the time evolution of a dark soliton in a one-dimensional Bose-Einstein condensate confined by a harmonic trap, obtained by solving the time-dependent GPE in one dimension, see Eq.~\eqref{eq:TDGPE}. The initial state is obtained by first solving the unperturbed GPE in the harmonic trap; subsequently, the wave function is modified by applying a localized $\tanh[(x-x_0)/L]$ profile for some lengthscale $L$, thereby approximately interpolating between $\psi_0$ and $-\psi_0$ over a short distance. In the case of repulsive interactions, the GPE generally supports dark soliton solutions with this hyperbolic-tangent profile~\cite{Pitaevskii2016,Pethick:2008}. For comparison in Fig.~\ref{fig:soliton}, we also show the evolution of the same initial wave function with interactions turned off, which makes the GPE equivalent to the standard Schr\"{o}dinger equation. Although the two systems begin from identical initial conditions, their subsequent dynamics are qualitatively different: the GPE supports a long-lived coherent structure that is not preserved by the corresponding linear evolution. 

\section{Fermions}
Fermionic systems can have at most one particle in each single-particle quantum state, as enforced by the Pauli exclusion principle. The simplest many-body wave function will therefore have a more complex structure than the condensate considered in Eq.~\eqref{eq:condensate}. Instead, we will have $N$ single particle states $\psi_i(\textbf{r}), i=1,\ldots,N$, and the many-body wave function will take the form of a Slater determinant

\begin{gather}
\Phi(\textbf{r}_1,\ldots,\textbf{r}_N)=\frac{1}{\sqrt{N!}}\det\psi_i(\textbf{r}_j).
\end{gather}

It is slightly more challenging to demonstrate that if one minimizes the energy for an arbitrary two-body potential, subject to the condition that all the single-particle states are orthonormal, one obtains the Hartree-Fock equations~\cite{ring2004nuclear}
\begin{gather}
-\frac{\hbar^2}{2m}\nabla^2 \phi_k(\textbf{r})+V_H(\textbf{r})\phi_k(\textbf{r})+\nonumber\\
\int d^3r'V_F(\textbf{r},\textbf{r}')\phi_k(\textbf{r}') = E_k \phi_k(\textbf{r})\label{eq:hf},
\end{gather}
where the Hartree potential is given by
\begin{gather}
V_H(\textbf{r})=\int d^3r' V_2(\textbf{r},\textbf{r}')n(\textbf{r}')\label{eq:hartreepot}\\
n(\textbf{r})=\sum_i \vert\phi_i(\textbf{r})\vert^2\label{eq:dens}
\end{gather}
and the Fock potential is given by
\begin{gather}
V_F(\textbf{r},\textbf{r}')=-V_2(\textbf{r},\textbf{r}')n(\textbf{r},\textbf{r}')\label{eq:fockpot}\\
n(\textbf{r},\textbf{r}')=\sum_i \phi_i(\textbf{r})\phi_i(\textbf{r}')^*.\label{eq:densmat}
\end{gather}
The wave functions $\phi_i(\textbf{r})$ were obtained from the original set $\psi_i(\textbf{r})$ by a unitary transformation while performing the variational procedure; a Slater determinant of these new single-particle wave functions differs from the original Slater determinant only by an overall phase factor. 

Evidently, dealing with an interacting fermion system is more challenging than that of the idealized BEC considered above. One must now solve a system of $N$ coupled nonlinear integro-differential Schr\"{o}dinger equations.  The coupling
between these equations arises from the fact that the
Hartree and Fock potentials appearing in each equation
depend upon all of the occupied single-particle wave
functions, through the density matrix
$n(\textbf{r},\textbf{r}')$. These potentials are examples
of the mean field potentials discussed in Sec.~\ref{sec:QMB}.

The notion of a self-consistently determined mean field
is particularly useful in describing the atomic nucleus,
in which the potential experienced by each nucleon
arises entirely from its interactions with the other
nucleons in the system. This is in contrast with the
case of an atom, where in addition to the mutual
interaction of the electrons, there is also the
Coulomb field of the nucleus, which acts on the
electrons like an external potential.

\section{Nuclear Density Functional Theory}

We have presented the equations of motion for an interacting
system of fermions. A natural next step would be to specify
the nuclear two-body potential $\hat{V}^{(2)}$, and thereby
solve the Hartree-Fock equations to determine the nuclear
ground state. However, the interaction between nucleons is highly
complex, involving spin- and isospin-dependent terms,
spin-orbit coupling, and the electrostatic repulsion
between protons.
Furthermore, one must also account for three-body and
potentially higher-order interactions between nucleons~\cite{Tews:2022}.
Although much progress has been made in developing
microscopic descriptions of these interactions, there is
another approach which has proven particularly successful
in describing the structure and dynamics of atomic nuclei,
namely nuclear density functional theory (DFT)~\cite{Vautherin:1972}.

In nuclear density functional theory one gives up on
trying to specify the exact interactions between nucleons
and instead constructs a nuclear energy density functional
(NEDF) to account for the effects of these interactions.
This approach is motivated in part by the theoretical
foundations of density functional theory established by
Hohenberg and Kohn~\cite{Hohenberg:1964}.
In practice, one postulates a functional form for the
NEDF, generally involving a number of phenomenological
parameters whose values are constrained by experimental
nuclear properties and microscopic calculations of
nuclear matter. Hundreds of NEDFs have been proposed
in the literature, often with very different functional
forms~\cite{Bulgac:2019c,Bender:2003,Schunck:2019}. These functionals offer an economical means of describing a broad
range of nuclear phenomena.

In nuclear density functional theory, we specify the
energy of the system in terms of an energy density
\begin{gather}
    E=\int d^3r\,\mathcal{E}(\mathbf{r}),
\end{gather}
where $\mathcal{E}(\mathbf{r})$ depends on a number of
densities constructed from the single-particle wave
functions, including the number density defined in Eq.~\eqref{eq:dens}. As in the preceding examples, the
single-particle wave functions are determined via the variational principle.

To illustrate the complexity of the kinds of energy
densities required to accurately describe the atomic
nucleus, we introduce the SeaLL1 nuclear energy density
functional~\cite{bulgac2018minimal}, a modern NEDF which
accurately describes nuclear
properties with a relatively small number of
phenomenological parameters:

\begin{gather}
\mathcal{E}_\text{SeaLL1}=\mathcal{E}_\text{KE}+\mathcal{E}_\text{Coulomb}+\mathcal{E}_\text{interactions},\\
\mathcal{E}_\text{KE}=\frac{\hbar^2}{2m}(\tau_n+\tau_p),\\
\mathcal{E}_\text{Coulomb}=\frac{e^2}{2}\int d^3r'\frac{n_p(\textbf{r})n_p(\textbf{r}')}{\vert\textbf{r}-\textbf{r}'\vert}-\frac{e^2\pi} {4}\bigg(\frac{3}{\pi}\bigg)^{4/3}n_p^{4/3}.
\end{gather}

The particularly complicated interaction term is given by

\begin{gather}
\mathcal{E}_\text{interactions}= \\\nonumber
a_0n_0^{5/3}+b_0n_0^2+c_0n_0^{7/3}+\\ \nonumber
\big(a_1n_0^{-1/3}+b_1+c_1n_0^{1/3}\big)n_1^2+\\ \nonumber
\big(a_2n_0^{-7/3}+b_2n_0^{-2}+c_2n_0^{-5/3}\big)n_1^4+\\ \nonumber
\eta_s\frac{\hbar^2}{2m}\big(\vert\nabla n_n\vert^2+ \vert\nabla n_p \vert^2\big)+\\ \nonumber
W_0\textbf{J}\cdot\nabla n_0-
W_0\textbf{s}\cdot\nabla\times \textbf{j}+\\ \nonumber
g_\text{eff}(\textbf{r})\big(\vert\kappa_p(\textbf{r})\vert^2+\vert\kappa_n(\textbf{r})\vert^2\big).\nonumber
\\\nonumber
\end{gather}
Here $n_0=n_n+n_p$ is the total nucleon number density,
and $n_1=n_n-n_p$ is the difference between the neutron
and proton number densities. The other quantities
appearing in the functional are the kinetic energy
density $\tau$, the spin-current density $\mathbf{J}$,
the spin density $\mathbf{s}$, the current density
$\mathbf{j}$, and the anomalous density $\kappa$,
the latter of which we shall discuss in Sec.~\ref{sec:beyondHF}. The vector densities $\mathbf{J}$, $\mathbf{s}$, and
$\mathbf{j}$ appearing here are the sums of the
corresponding neutron and proton densities, and
$g_\text{eff}(\mathbf{r})$ is the effective pairing
coupling constant. We refer the reader to
Ref.~\cite{bulgacLISE} for the explicit expressions
for these densities in terms of the single particle states.
The various potentials entering the single-particle
Hamiltonian are obtained by taking certain functional derivatives
of the total energy with respect to the corresponding
densities~\cite{bulgacLISE}. For example, the scalar potential for nucleons
of species $q=n,p$ is given by
$U_q(\mathbf{r})=\delta E/\delta n_q(\mathbf{r})$.

The complexity of this NEDF reflects the richness of the physics which must be accounted for in describing the atomic nucleus, and it stands in stark contrast to the energy density for the idealized BEC, shown in the integrand of Eq.~\eqref{eq:gpefunctional}. In the case of the GPE in Eq.~\eqref{eq:GPE}, we had a single term depending on the total number density of its constituent atoms. In the case of nuclear matter there are contributions which depend on the imbalance between the neutron and proton number densities, on spatial gradients of the densities, on the spin-orbit interaction, as well as the spin and current densities. Finally, it is possible to include terms that give rise to the effects of nuclear superfluidity, see Sec.~\ref{sec:beyondHF}, which are associated with the anomalous densities $\kappa_q$. We refer the interested reader to the original paper~\cite{bulgac2018minimal} for a detailed discussion of the physical motivation and construction of this functional. In the Hartree-Fock calculations presented in the
following sections, we neglect the contribution
to the nuclear energy density associated with the
pairing interaction, and we return to this topic in Sec.~\ref{sec:beyondHF}.

The single-particle Hamiltonian is given by~\cite{bulgacLISE}
\begin{gather}\label{eq:spham}
    \hat{h}_q=-\frac{\hbar^2}{2m}\nabla^2+U_q(\mathbf{r})\\ \nonumber -i\mathbf{W}_q(\mathbf{r})\cdot\left(\mathbf{\nabla}\times\mathbf{\sigma}\right)+\mathbf{S}_q(\mathbf{r})\cdot\mathbf{\sigma}
    \\\nonumber+\frac{1}{i}\left(\mathbf{\nabla}\cdot\mathbf{A}_q(\mathbf{r})+\mathbf{A}_q(\mathbf{r})\cdot\mathbf{\nabla}\right),
\end{gather}
where $q=n,p$ and $\boldsymbol{\sigma}$ is the vector
of Pauli matrices. The terms in the first line are the familiar kinetic and potential energy operators encountered in single-particle quantum mechanics. The remaining terms account for the coupling of the spin and spatial degrees of freedom of the nucleons, including the spin-orbit interaction, as well as contributions associated with the spin and current densities of the nucleus.

The equations determining the stationary states and the
time-dependent evolution of the single-particle wave
functions are thus given by
\begin{align}
    \hat{h}_q\phi_{k,q}(\mathbf{r})
    &= E_{k,q}\phi_{k,q}(\mathbf{r}),
    \label{eq:nuclearHF}\\
    i\hbar\frac{\partial}{\partial t}
    \phi_{k,q}(\mathbf{r},t)
    &= \hat{h}_q\phi_{k,q}(\mathbf{r},t).
    \label{eq:nuclearTDHF}
\end{align}
These are conventionally referred to as the Hartree-Fock
(HF) and time-dependent Hartree-Fock (TDHF) equations,
respectively, although they have here been obtained
within the framework of density functional theory.
Whereas the original Hartree-Fock equations,
Eqs.~\eqref{eq:hf},~\eqref{eq:hartreepot}, and~\eqref{eq:fockpot}, were derived
from an explicitly specified microscopic interaction,
the mean field potential in the present case is obtained from
a nuclear energy density functional. We solved the HF and TDHF equations to obtain the results in Sections~\ref{sec:structure} and \ref{sec:dynamics} respectively.

It is important to emphasize again that the various mean field potentials appearing in this single-particle Hamiltonian---namely, $U_q,\mathbf{W}_q,\mathbf{S}_q,\text{ and } \mathbf{A}_q$---are themselves functions of the various densities defined above, and hence depend on the single-particle wave functions. The resulting equations of motion therefore constitute a rather complicated system of coupled nonlinear partial differential equations. Nevertheless, their numerical solution proceeds according to essentially the same principles encountered in our earlier discussion of the GPE and Hartree-Fock equations. 

\section{Numerical Implementation}

The numerical solution of nuclear density functional theory is a substantial problem in computational physics, and we will provide only a brief overview here, referring interested readers to the work of Bulgac and Forbes on the discrete variable representation~\cite{Bulgac:2013} and Jin et al. on the LISE code~\cite{bulgacLISE} for more detailed treatments. The nuclear structure and dynamics calculations presented
in the following sections were performed using the
\texttt{nedf-py} package developed for this
work~\cite{Corbin:nedf-py}.

The single-particle wave functions are discretized on a three-dimensional spatial lattice. For a nucleus consisting of $A$ nucleons, each represented by a two-component spinor
\begin{gather}
    \psi_k(x) \equiv \psi_{k,\uparrow}(\textbf{r})\vert \uparrow \rangle+\psi_{k,\downarrow}(\textbf{r}) \vert \downarrow\rangle, \label{eq:psix}
\end{gather}
the Hartree-Fock problem is equivalent to solving $2A$ coupled nonlinear partial differential equations. In the important case of $^{208}$Pb, considered in this work, this amounts to 416 coupled equations, each describing a complex-valued function defined on a three-dimensional lattice. For a lattice of size $28^3$, this corresponds to more than nine million complex wave-function amplitudes. In the time dependent problem, this number of new amplitudes must be generated at every time step. Nuclear density functional theory is therefore a computationally demanding framework, even for comparatively modest nuclear systems. 

In the static case, the problem reduces to the iterative diagonalization of the single-particle Hamiltonian, see Eq.~\eqref{eq:nuclearHF}. The discrete variable representation (DVR) discussed by Bulgac and Forbes~\cite{Bulgac:2013,bulgacLISE} provides an efficient representation of these operators. Starting from an initial guess for the single-particle states, the Hamiltonian is constructed and diagonalized, the densities are updated, and the procedure is repeated until self-consistency is achieved. These calculations can be performed efficiently using sparse Hermitian eigensolvers, such as those available in the GPU-accelerated CuPy library~\cite{Okuta:2017}. 

For time-dependent calculations, the single-particle wave functions are propagated using standard time-integration schemes, such as Runge–Kutta methods, with the Hamiltonian updated throughout the evolution to account for the changing densities. Spatial derivatives, and in particular the action of the kinetic-energy operator, can be evaluated efficiently using fast Fourier transforms (FFTs). A detailed description of an optimized implementation of these methods is provided in Ref.~\cite{bulgacLISE}.

One attractive feature of this approach is that the computational cost is governed primarily by the spatial lattice size and the number of single-particle orbitals. Consequently, systems containing hundreds of interacting fermions can be studied using comparatively modest computational resources. Indeed, all of the calculations presented in Secs.~\ref{sec:structure} and ~\ref{sec:dynamics} can be performed on a single desktop computer, optionally equipped with a GPU. At the opposite extreme, the preparation of initial conditions for the superfluid fission calculations discussed below can require the repeated diagonalization of enormous matrices, in some cases exceeding 1.1 million rows and columns, using tens of thousands of GPUs and distributed eigensolvers such as ELPA~\cite{Marek:2014}. The basic numerical problem is nevertheless closely related to the much smaller calculations considered here.

\section{Nuclear Structure}\label{sec:structure}

\subsection{Closed Shell and Open Shell Nuclei}
The electronic states in an atom organize into
shells, and the complete occupation of these shells gives rise to the
stability and chemical inertness of the noble gases. In an analogous way,
nucleons moving in the nuclear mean field also exhibit
a characteristic shell structure. The particle
numbers corresponding to particularly pronounced
shell closures are given the colorful name
of \textit{magic numbers}. The commonly accepted set of magic numbers for atomic nuclei includes 2, 8, 20, 28, 50, 82,
and 126~\cite{Mayer:1949,Haxel:1949}. An additional source of rich nuclear structure arises from the nucleus' composition from two species
of fermions, neutrons and protons, which exhibit
broadly similar shell structures. Nuclei may
therefore be singly or doubly magic, depending
on whether one or both species of nucleons form
closed shells.

The Hartree-Fock approximation is particularly well
suited to the description of closed-shell nuclei,
for which many of the additional complications
associated with partially occupied shells can be
neglected. When a set of single-particle shells is completely occupied, there is typically an energy gap separating the occupied orbitals from the lowest unoccupied states. Small changes in the self-consistent potential therefore tend not to alter which states are occupied, and the resulting density changes smoothly during the iterative procedure. Open-shell nuclei present a more delicate problem. Several candidate single-particle states may lie close to the Fermi energy, so that relatively small changes in the mean field can change their ordering and hence the occupation pattern used to construct the next iteration.

\begin{figure}
\begin{center}
\includegraphics[width=\columnwidth]{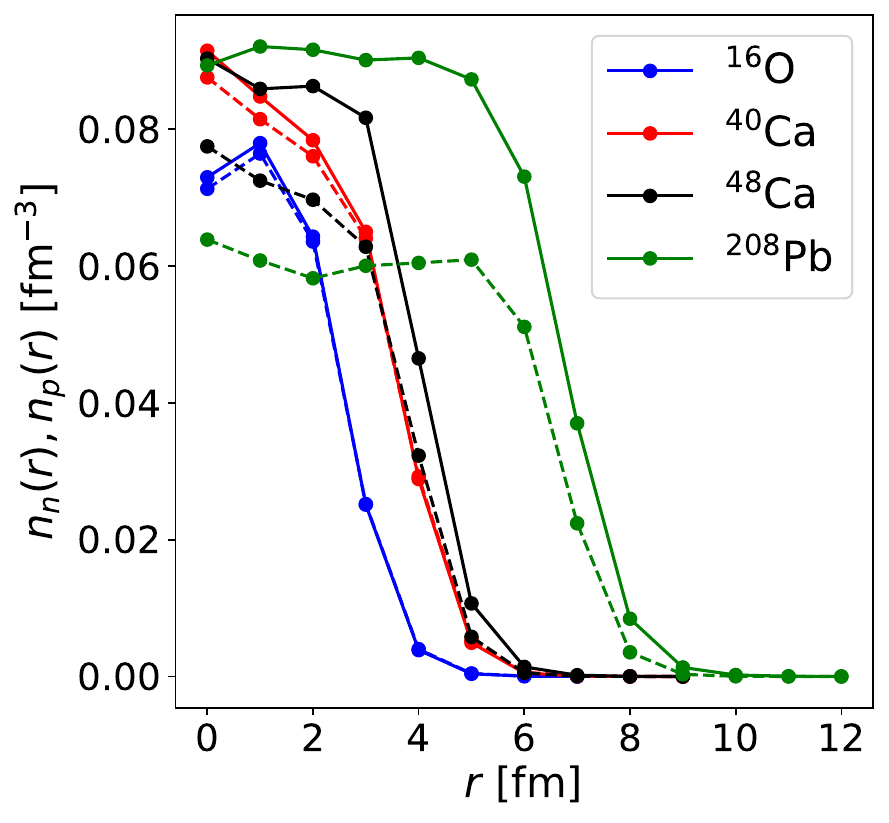}
\end{center}
\caption{\label{fig:dens}Radial neutron (solid lines) and proton
(dashed lines) number density profiles for four
doubly magic nuclei. These profiles illustrate the
saturation property of nuclear matter: as the number
of nucleons increases, the spatial extent of the
nucleus grows, while the total number density in
its interior remains approximately constant, about 0.16 particles per cubic femtometer.}
\end{figure}

In Fig.~\ref{fig:dens},  the proton and neutron radial density profiles are shown for several representative double magic nuclei. The density profiles illustrate one of the characteristic properties of atomic nuclei: nuclear matter approximately saturates. As increasingly heavy nuclei are considered, the central density does not continue to grow without bound. Instead, the additional nucleons predominantly increase the spatial extent of the nucleus, while the density in its interior remains roughly the same magnitude. This behavior is qualitatively different from what one might expect for particles confined by a fixed external potential, and reflects the self-bound character of the nucleus and the saturation properties encoded in the nuclear energy density functional~\cite{bulgac2018minimal}.

\begin{figure}
\begin{center}
\includegraphics[width=\columnwidth]{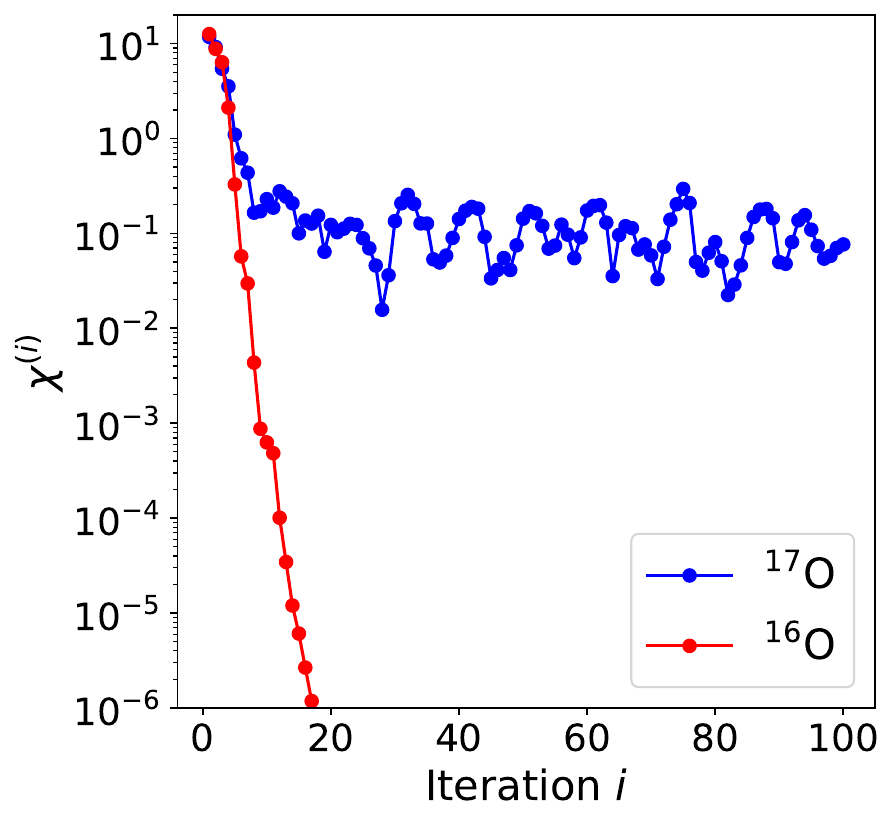}
\end{center}
\caption{Convergence of the single-particle energies
during the self-consistent Hartree-Fock iteration
for $^{16}$O and $^{17}$O, as characterized by the
convergence measure $\chi^{(i)}$, see Eq.~\eqref{eq:chi}. Whereas the
closed-shell nucleus $^{16}$O converges rapidly,
the open-shell nucleus $^{17}$O exhibits persistent
fluctuations.\label{fig:converge} }
\end{figure}

\begin{figure}
\begin{center}
\includegraphics[width=\columnwidth]{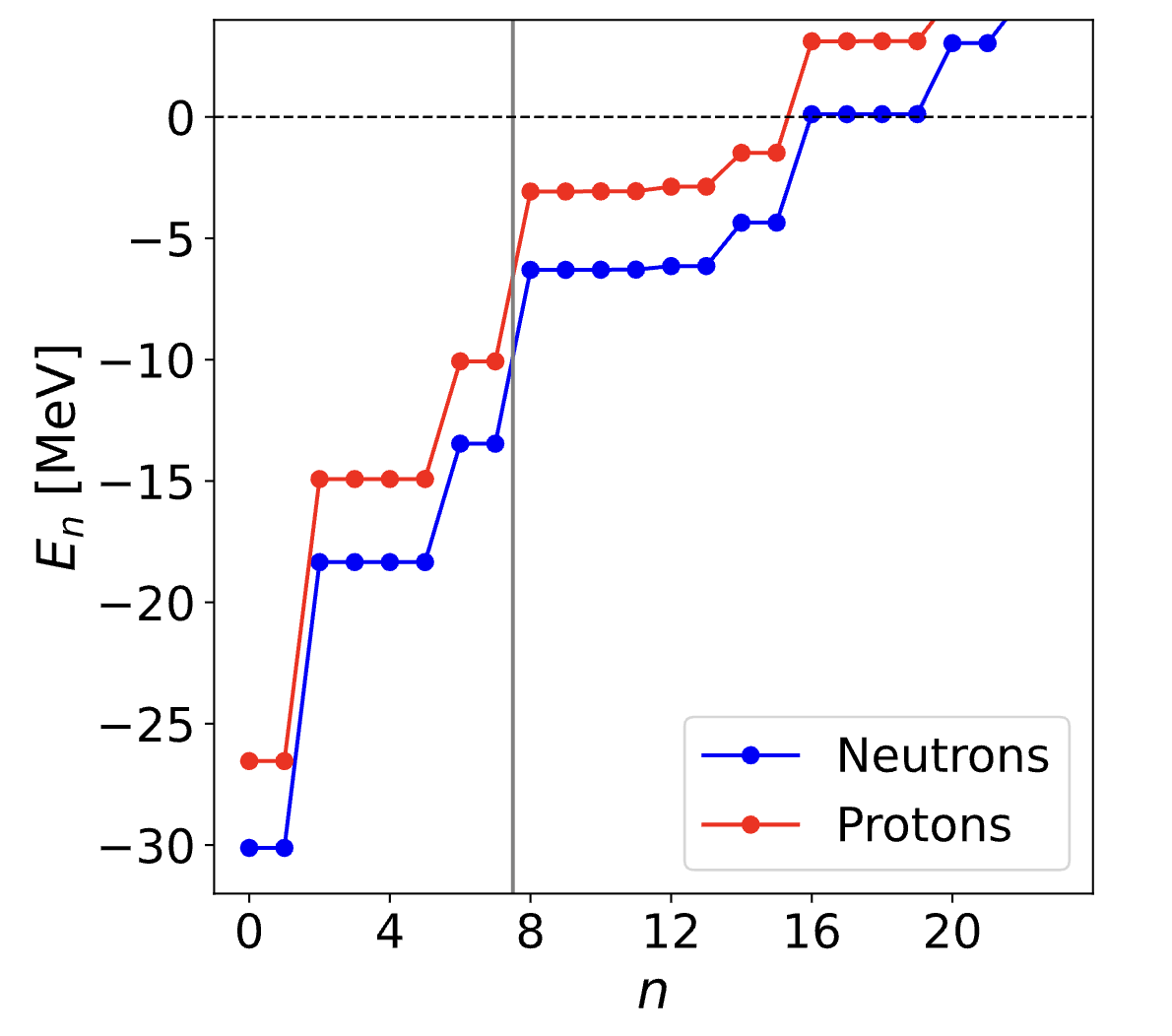}
\end{center}
\caption{
Neutron and proton single-particle energy
spectra in the self-consistent Hartree-Fock
potential of $^{16}$O. The vertical line indicates
the Fermi level, separating the occupied from the unoccupied single-particle states. Note also the shell gap separating
the occupied and unoccupied orbitals, as well as
the near degeneracy of the neutron (and proton) orbitals
immediately above the Fermi level, which helps
explain the convergence difficulties encountered
for $^{17}$O in Fig.~\ref{fig:converge}. The proton spectrum is
shifted relative to the neutron spectrum due in
part to the Coulomb interaction.\label{fig:energies}}
\end{figure}

\begin{figure*}[t]
    \centering
    \includegraphics[width=\textwidth]{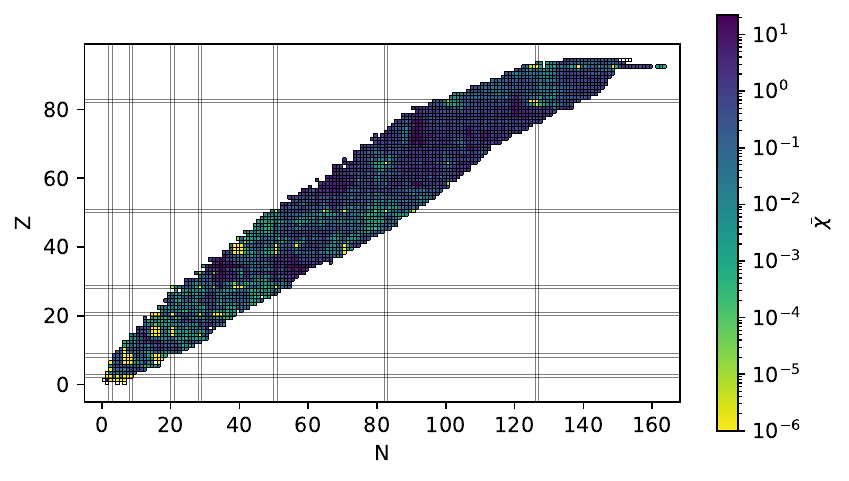}
   \caption{Results of 50 self-consistent Hartree--Fock iterations for 3,095 nuclides across the nuclear chart, each beginning from a Woods--Saxon initial condition, with no imposed spatial symmetry restrictions. The color scale indicates the convergence measure $\overline{\chi}=\frac{1}{10}\sum_{i=40}^{49}\chi^{(i)}$, obtained by averaging over the last ten values of $\chi^{(i)}$, and is reported on a logarithmic scale. The horizontal and vertical lines indicate the conventional proton and neutron magic numbers, respectively. The number of converged nuclei as a function of the convergence cutoff is reported in Table~\ref{tab:nuclear_chart_convergence}.}
    \label{fig:nuclearchart}
\end{figure*}

Fig.~\ref{fig:converge} illustrates a pronounced difference in the behavior of the self-consistent Hartree–Fock iteration for the closed-shell nucleus \(^{16}\mathrm{O}\) and the open-shell nucleus \(^{17}\mathrm{O}\). For \(^{16}\mathrm{O}\), the changes in the single-particle energies decrease rapidly with iteration number, indicating convergence toward a stable self-consistent solution. In contrast, for \(^{17}\mathrm{O}\) the initial decrease is followed by persistent oscillations, and the calculation fails to converge even after many iterations. We attribute this behavior to the presence of several nearly degenerate single-particle states near the Fermi surface: small changes in the mean field can alter their ordering, changing which state is occupied by the additional neutron and thereby producing a different density and mean field on the subsequent iteration, see Fig.~\ref{fig:energies}. This simple example illustrates both the special numerical stability of closed-shell Hartree–Fock solutions and some of the additional complications that arise in applying a mean-field description to open-shell nuclei without taking into account other effects which are known to be present, such as interparticle interactions beyond those encoded by the mean field, most particularly the pairing interaction.

A simple approximation to the ground state of
$^{17}$O can be constructed by retaining a frozen
$^{16}$O core and placing the additional neutron
in one of the nearly degenerate single-particle
states above the Fermi level; see Fig.~\ref{fig:energies}.
One thereby constructs a Pauli-blocked Slater determinant
whose density inherits the deformation of the
additional orbital, since the doubly magic $^{16}$O
core is spherical. The near-degeneracy of these
configurations suggests that a more complete
description of the nuclear ground state may be
constructed by considering superpositions of such
Slater determinants.

One way to proceed beyond the single Slater
determinant description is to construct a many-body
wave function as a superposition of Slater
determinants, in which case the problem becomes
the determination of the expansion amplitudes.
This is the basis of configuration interaction
(CI) methods, of which the nuclear shell model
is an example~\cite{ring2004nuclear}. Another approach is to explicitly
incorporate the effects of the pairing interaction,
which is particularly important for open-shell
nuclei. We will return to both of these ideas
in the final section of this paper.

\subsection{Nuclear Chart}

Having examined a few representative nuclei, we now consider the application of Hartree–Fock theory across the table of nuclides. Fig.~\ref{fig:nuclearchart} presents the results of a systematic survey of 3,095 nuclides, covering nuclei with experimentally known properties up to proton number $Z = 94$ (plutonium). For each nucleus, we perform 50 iterations of a GPU-accelerated Hartree–Fock solver written in Python~\cite{Corbin:nedf-py}, beginning from an approximate Woods–Saxon single-particle potential and imposing no spatial symmetry restrictions. The entire calculation was performed over 24 days on a single desktop computer equipped with an NVIDIA RTX 4090 GPU. Although these calculations are not systematically continued until convergence, they provide an interesting illustration of the behavior of the self-consistent Hartree–Fock procedure across the nuclear chart. Convergence here is characterized by the degree to which the single particle energies change between iterations, according to
\begin{equation}
\chi^{(i)} =
\sum_{q=n,p}
\sqrt{
    \sum_{k=1}^{N_q}
    \left(E_{k,q}^{(i)}-E_{k,q}^{(i-1)}\right)^2
},\label{eq:chi}
\end{equation}
where $i$ refers to the number of iterations and
$N_q$ is the number of nucleons of species $q$.
Throughout this section, $\overline{\chi}$ denotes
the average of this quantity over the last ten
self-consistent iterations performed.

\begin{table}[htbp]
\centering
\begin{tabular}{ccc}
\hline\hline
$\overline{\chi}$ cutoff (MeV) & Nuclides & Percentage \\
\hline
$10^{-2}$ & 558  & 18.03\% \\
$10^{-3}$ & 187  & 6.04\% \\
$10^{-4}$ & 101  & 3.26\% \\
$10^{-5}$ & 92   & 2.97\% \\
$10^{-6}$ & 80   & 2.58\% \\
\hline\hline
\end{tabular}
\caption{Number and percentage of the 3,095 nuclides
for which the convergence measure, averaged over the
last ten self-consistent iterations, falls below the
indicated cutoff. The set of nuclides considered was chosen to match those
listed in the IAEA LiveChart of Nuclides~\cite{IAEA:LiveChart} for $Z \leq 94$,
with the exception of a small number of the most
neutron-rich plutonium isotopes.}
\label{tab:nuclear_chart_convergence}
\end{table}

Note that the number of converged nuclei becomes relatively insensitive to the choice of convergence criterion below $\overline{\chi}=10^{-4}$ MeV, indicating that approximately one hundred nuclei have achieved a high degree of self-consistency within just 50 iterations.

An interesting feature of Fig.~\ref{fig:nuclearchart} is the highly nonuniform convergence of the calculations. Although the same numerical procedure is applied to every nucleus, certain regions exhibit rapid convergence toward a stationary solution, while in others the single-particle energies continue to fluctuate substantially after 50 iterations. This behavior is closely related to the underlying shell structure of nuclei. As discussed above for $^{16}$O and $^{17}$O, nuclei with closed shells are often particularly well suited to a Hartree–Fock description, since the occupied single-particle states are separated from the unoccupied states by an appreciable energy gap, see Fig.~\ref{fig:energies}. The convergence map in Fig.~\ref{fig:nuclearchart} exhibits regions of enhanced numerical stability near known shell closures, reflecting the importance of shell structure in determining the behavior of the self-consistent iteration. However, the connection is not universal: convergence also depends on the numerical algorithm, the initial conditions, and the possibility of competing nuclear configurations. Furthermore, the study of the nuclear chart reveals
quite a few well-converged solutions away from
closed shells. Note the presence
of three $3\times3$ squares of well-converged
solutions, centered on the $N=Z$ nuclei $^{14}$N,
$^{30}$P, and $^{78}$Y. Interestingly, all three
squares are centered on odd-odd nuclei. In the
case of $^{30}$P and $^{78}$Y, both the neutron
and proton numbers lie approximately midway
between adjacent magic numbers. There are other
interesting examples of convergence among heavy
open-shell nuclei, including several isotopes
of uranium.

We emphasize that failure to converge within 50 iterations does not imply that a nucleus cannot be described within Hartree–Fock theory, nor does numerical convergence alone establish that the lowest-energy configuration has been found. More sophisticated numerical methods, different initial conditions, or simply additional iterations may improve convergence substantially. Furthermore, even a fully converged Hartree–Fock solution does not necessarily provide an accurate description of the physical nucleus, particularly for open-shell systems where pairing correlations and other effects beyond the single-determinant approximation can play an important role, as discussed above.  

For those nuclei that do converge,
the self-consistent solution provides far
more information than the total binding energy
alone. In fact, from the one-body density matrix,
Eq.~\eqref{eq:densmat}, the expectation value of
any one-body observable can be calculated. Among
the interesting quantities accessible in this way
are the root-mean-square radii of the neutron
and proton distributions, the thickness of the
neutron skin, and the various multipole moments
characterizing nuclear deformation. The spectrum
of the self-consistent single-particle Hamiltonian
reveals the shell structure of the nucleus, see
Fig.~\ref{fig:energies}, while differences in the
total energies of neighboring nuclei yield nucleon
separation energies. Many of these quantities can
be compared directly with experimental measurements,
providing a means of assessing the accuracy of the
underlying nuclear energy density functional.
The calculations presented here are thus intended
not as an exhaustive investigation of nuclear
structure, but rather as a starting point from
which the interested reader may investigate a wide
variety of nuclear phenomena. The stationary
solutions also constitute the starting point for
many of the investigations of nuclear dynamics
to which we turn next.

\section{Nuclear Dynamics}\label{sec:dynamics}
\subsection{Giant Dipole Resonance}
\begin{figure*}[t]
\begin{center}
\includegraphics[width=\textwidth]{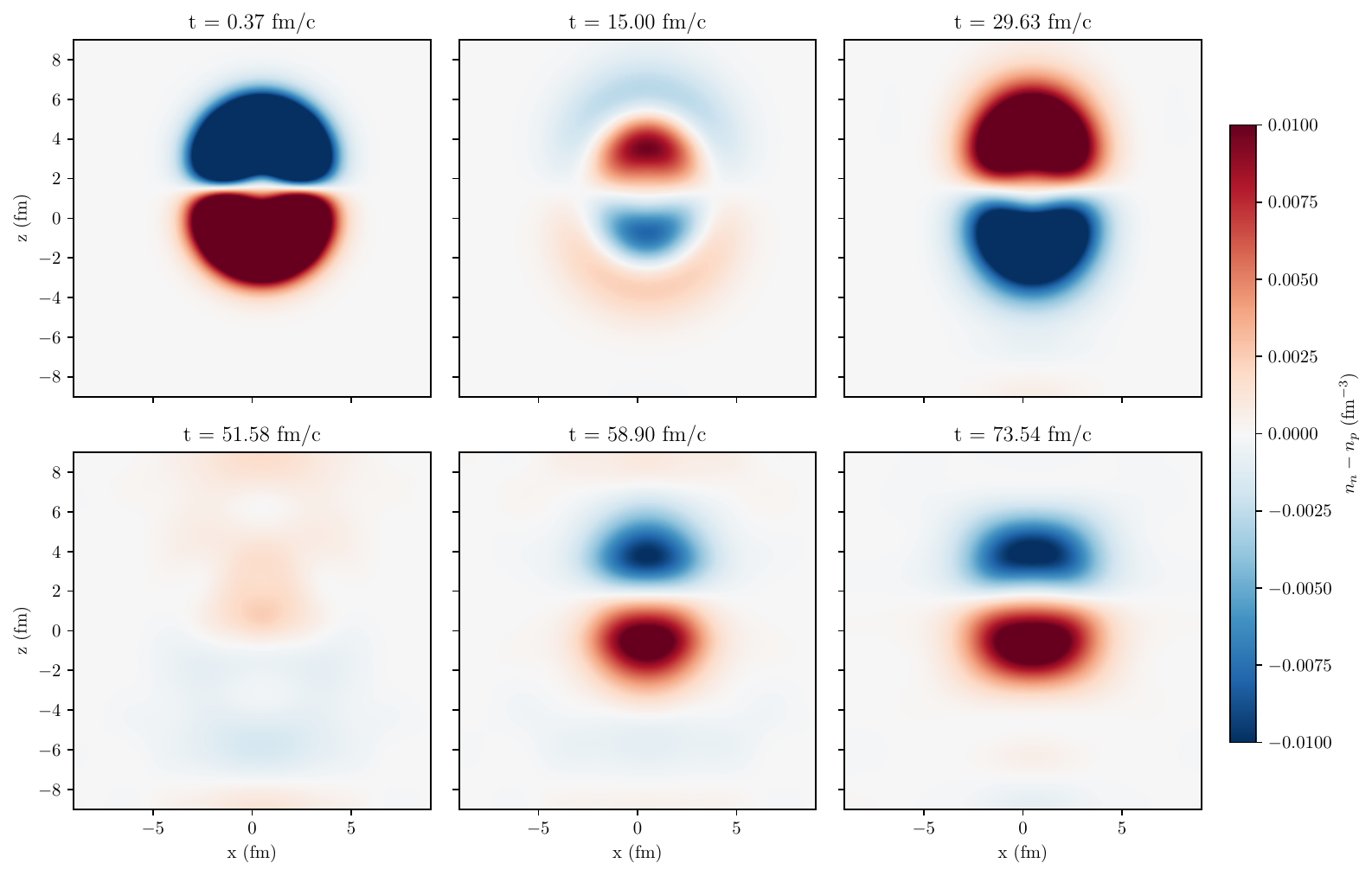}
\end{center}
\caption{Representative snapshots of the nuclear density distributions of $^{16}$O during the excitation of a giant dipole resonance. Plotted is the difference between the neutron and proton number densities in the $xz$ plane, $n_n(x,0,z,t)-n_p(x,0,z,t)$, in units of fm$^{-3}$. The initial state is prepared by displacing the neutron and proton distributions relative to one another by 2 fm. The restoring force generated by the self-consistent nuclear mean field gives rise to out-of-phase oscillations of the two matter distributions.}
\label{fig:GDR}
\end{figure*}

\begin{figure}
\begin{center}
\includegraphics[width=\columnwidth]{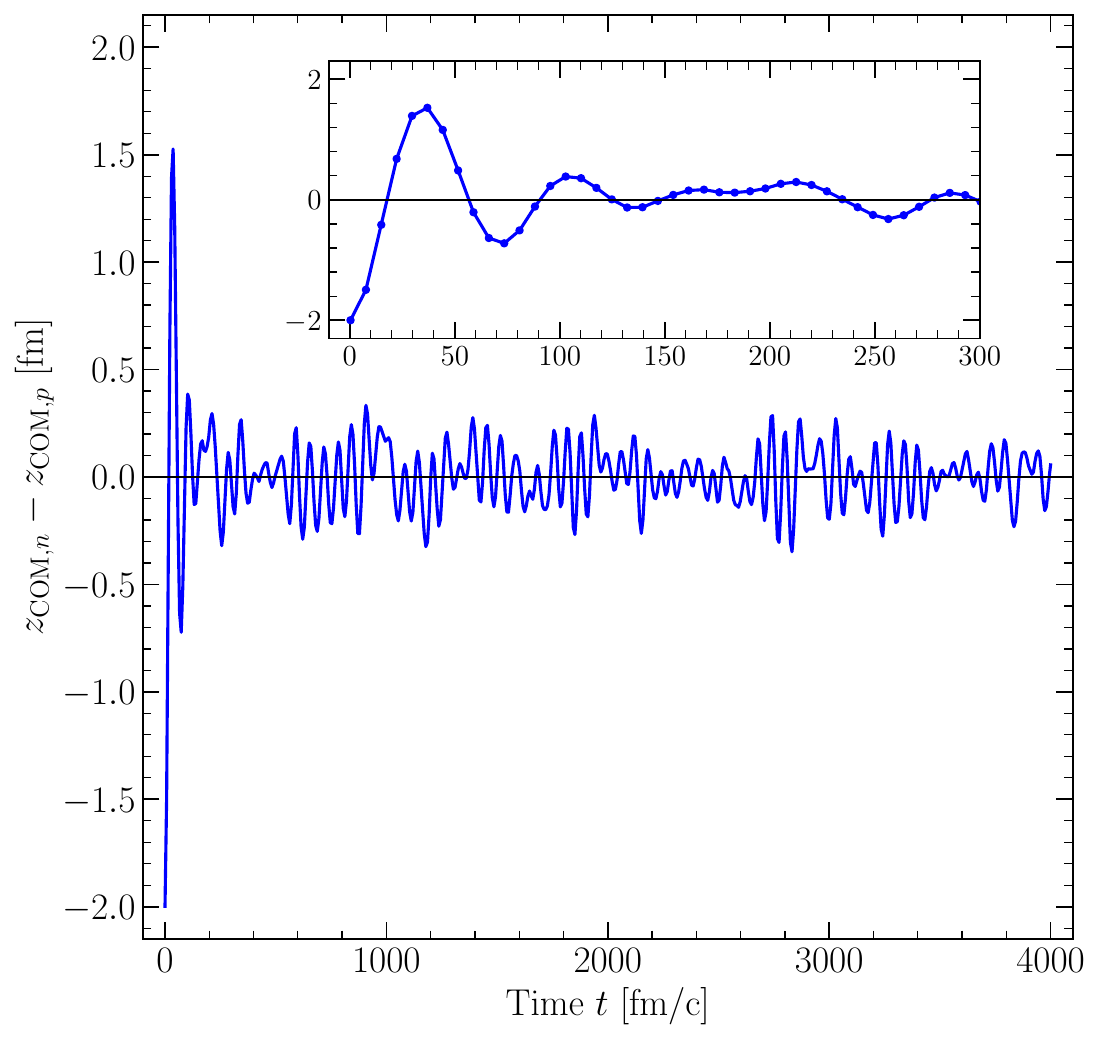}
\end{center}
\caption{Time evolution of the relative displacement of the centers of mass of the neutron and proton distributions during the giant dipole resonance. The inset shows the initial large-amplitude oscillations, which are rapidly damped over a timescale of approximately 200 fm/$c$. Smaller, somewhat irregular oscillations persist throughout the remainder of the simulation, with intermittent revivals in their amplitude. The damping of the collective motion emerges naturally from the microscopic equations of motion, despite the absence of any explicitly dissipative 
terms.}
\label{fig:gdrcom}
\end{figure}

One of the simplest examples of nucleonic collective motion in atomic nuclei is the giant dipole resonance (GDR), in which the neutron and proton clouds of a nucleus oscillate out of phase with one another~\cite{Nakatsukasa:2016,Stetcu:2011}. This mode can be excited experimentally by the absorption of photons, or by the strong electromagnetic fields generated in the passage of relativistic heavy ions in close proximity to one another, even in the absence of direct nuclear contact. To numerically excite this mode, we begin with a nucleus in its Hartree–Fock ground state and translate the neutron and proton single-particle wave functions relative to one another by 2 fm, before allowing the system to evolve freely under the time-dependent Hartree–Fock equations. The nuclear interaction provides a restoring force which favors the spatial overlap of the two matter distributions. This collective motion is particularly apparent in Fig.~\ref{fig:GDR}, in which we plot the difference between the neutron and proton number densities at several representative times.

We can characterize this motion by calculating the difference between the centers of mass of the neutron and proton clouds,
\begin{equation}
\begin{split}
z_{\mathrm{COM},n}(t)-z_{\mathrm{COM},p}(t)
&= \frac{1}{N}\int d^3r\,z\,n_n(\mathbf{r},t) \\
&\quad - \frac{1}{Z}\int d^3r\,z\,n_p(\mathbf{r},t).
\end{split}
\end{equation}
The time evolution of this quantity is shown in Fig.~\ref{fig:gdrcom}. Interestingly, the initial large-amplitude oscillation is rapidly damped, over a timescale of approximately $200~\mathrm{fm}/c$, after which much smaller and somewhat irregular oscillations persist throughout the remainder of the simulation, with intermittent revivals in their amplitude.

This dissipation of collective motion occurs despite the absence of any explicitly dissipative terms in the equations of motion. Aside from the possibility of nucleon emission, the nucleus has no mechanism within the present TDHF description by which to lose its excitation energy. Initially the excitation energy is associated with the collective motion of the neutron and proton clouds relative to one another. As the system evolves,
this energy is redistributed among the microscopic
degrees of freedom of the nucleus. Although the individual
single-particle wave functions continue to undergo
nontrivial dynamics, their motion is no longer coordinated
in such a way as to produce large-amplitude oscillations
of the neutron and proton clouds. This relatively simple calculation thus illustrates how the damping of collective motion can emerge from the underlying microscopic, conservative equations of motion.

\subsection{Multinucleon Transfer Reactions}
Another interesting example of large-amplitude
collective motion in atomic nuclei occurs in low-energy 
collisions of heavy ions.  When two nuclei collide with
sufficient energy to overcome their mutual Coulomb repulsion,
their matter distributions can come into contact and interact
strongly, giving rise to complex dynamics. Among the possible outcomes of such collisions are multinucleon transfer reactions~\cite{Sekizawa:2013}, in which nucleons
are exchanged between the two ions before they once again
separate. Such reactions are of considerable experimental
interest as a means of producing rare isotopes, and they offer a possible avenue for the synthesis
of neutron-rich superheavy nuclei. TDHF theory constitutes one of the
principal microscopic theoretical tools for their study. For a broader discussion of this problem, see~\cite{Godbey:2025,Kafker2026eGCM}.

To simulate a heavy-ion collision, the two nuclei are first
prepared separately in their Hartree-Fock ground states,
and are subsequently boosted toward one another.
The resulting dynamics depend on the species
under consideration, the collision energy, and the impact
parameter. Broadly speaking, for collision energies in the
vicinity of the Coulomb barrier, one can distinguish three
possible scenarios. 
\begin{enumerate}
    \item At sufficiently small impact parameters,
the two nuclei may merge into a composite system which
does not separate over the duration of the simulation.
    \item At large impact parameters, the nuclear matter distributions
do not appreciably overlap, and the dynamics are dominated
by the Coulomb interaction. This is equivalent to the familiar
Rutherford scattering process. 
    \item In the intermediate regime,
the two nuclei may come into contact, temporarily orbit
one another, undergo substantial deformation, exchange
nucleons, and eventually separate.
\end{enumerate}

\begin{figure}
\begin{center}
\includegraphics[width=0.95\columnwidth]{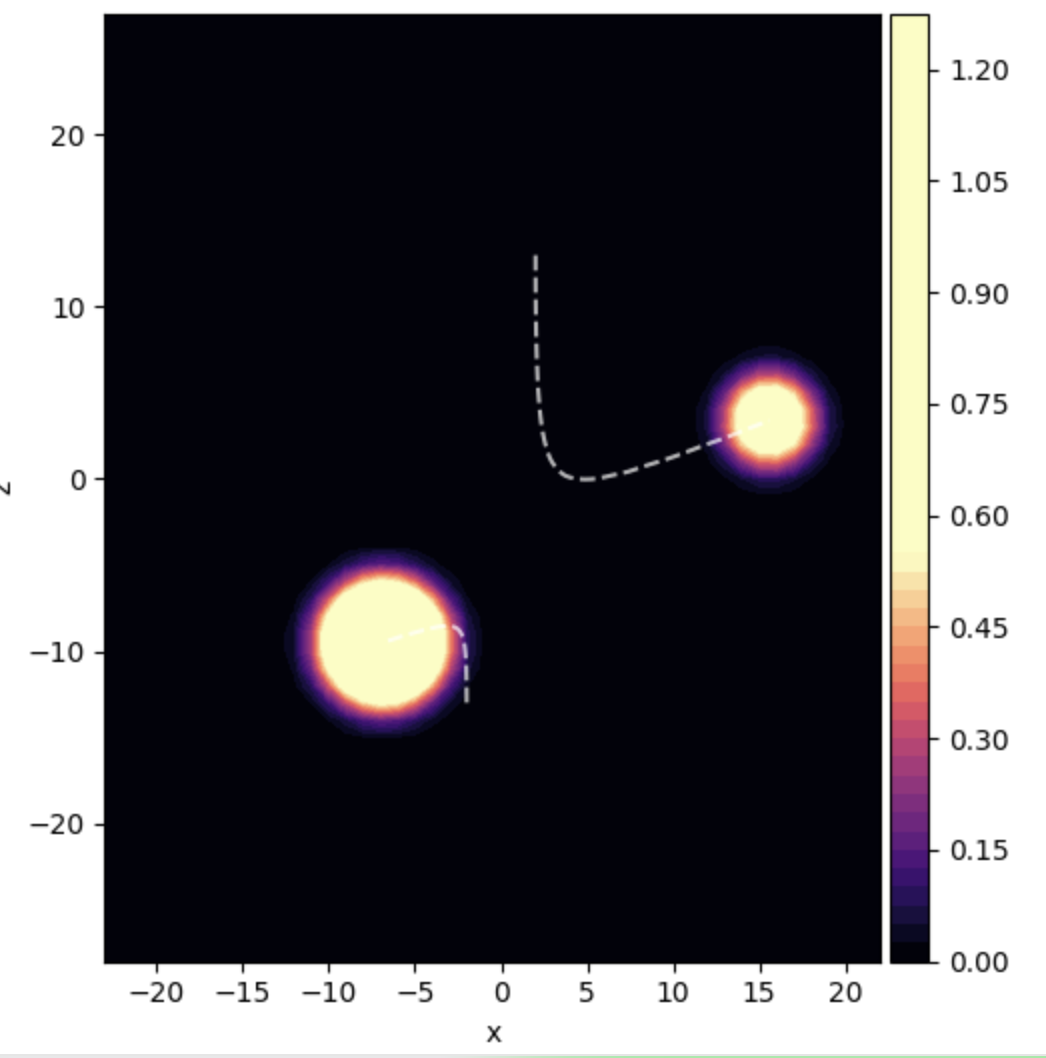}
\end{center}
\caption{
Rutherford scattering of \(^{16}\mathrm O\) and \(^{48}\mathrm{Ca}\) at an energy below the Coulomb barrier, with impact parameter \(b=4\) fm. It was through observations of this same scattering mechanism, using alpha particles incident on thin metal foils, that Geiger and Marsden obtained the experimental evidence from which Rutherford inferred the existence of the atomic nucleus in 1911~\cite{Rutherford:1911}. Plotted is the density projected onto the scattering plane, $\int dy n(x,y,z)$ in units of fm$^{-2}$.
\label{fig:ruthscatt}}
\end{figure}

\begin{figure*}[t]
\begin{center}
\includegraphics[width=0.7\textwidth]{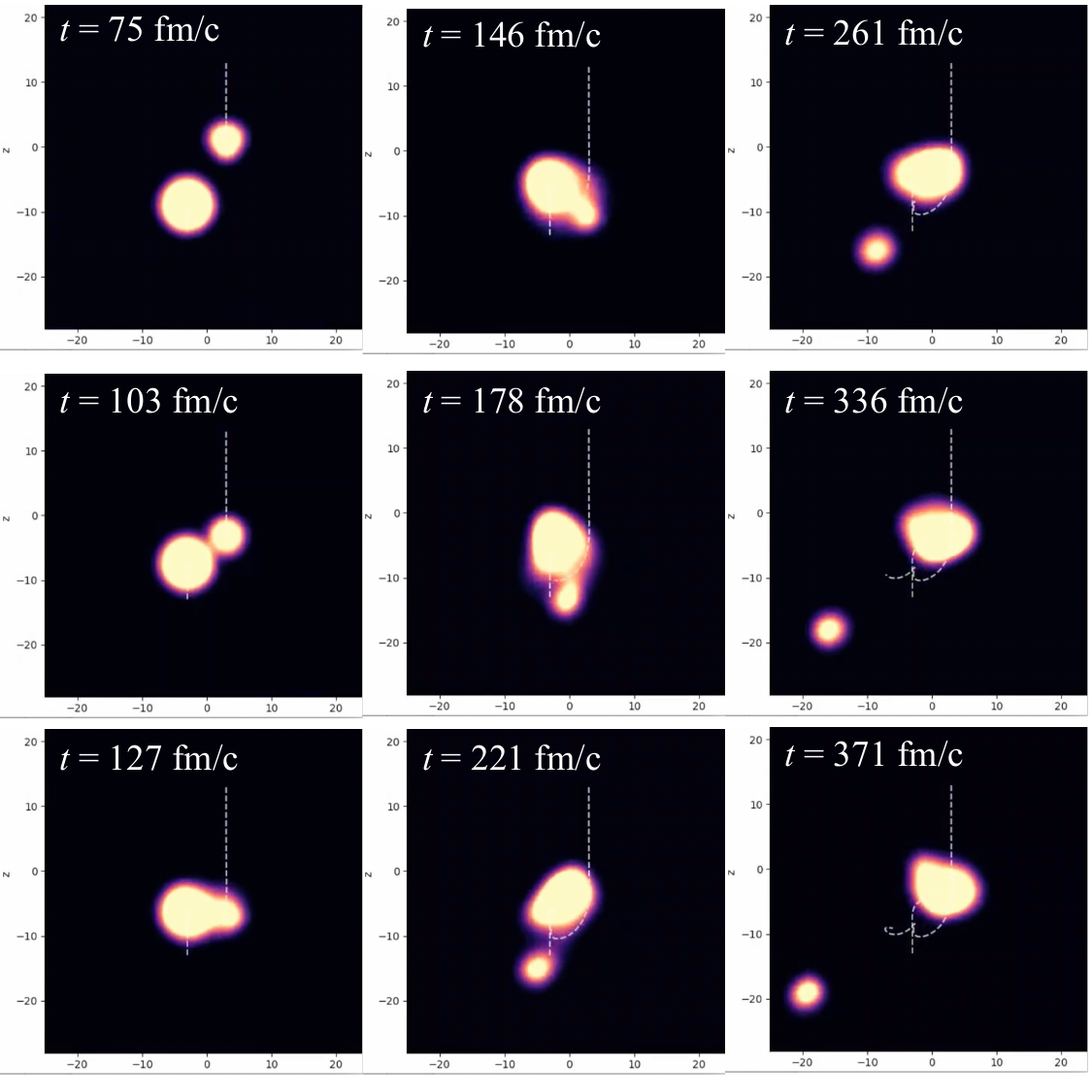}
\end{center}
\caption{A grazing collision between two doubly
magic nuclei, $^{16}$O and $^{48}$Ca, at an energy
above the Coulomb barrier. A temporary composite
system is formed, which rotates and undergoes
substantial deformation before the neck ruptures
and the ions once again separate. The initially
lighter nucleus has become visibly smaller,
indicating a transfer of nucleons from the light
to the heavy ion. Note also that the heavy
fragment continues to rotate after separation.
The color scale is the same as in the preceding
figure. Time increases down the columns.
\label{fig:complexshapes}}
\end{figure*}

The simplest of these scenarios is illustrated in
Fig.~\ref{fig:ruthscatt}, where the centers of mass of
the two nuclei closely follow the trajectories expected
for classical point particles interacting through the
Coulomb potential. 

A more complex process is observed in Fig.~\ref{fig:complexshapes}, which shows
a grazing collision between $^{16}$O and $^{48}$Ca. In this case,
the collision energy exceeds the Coulomb barrier,
allowing the nuclear matter distributions to come
into contact and interact strongly.
The two nuclei temporarily form a composite system,
which undergoes a sequence of shape transformations before the neck connecting the two fragments ruptures, and the ions once again separate.
Even after separation, the heavier fragment continues
to exhibit collective motion in the form of rotation.
Furthermore, one can observe that the initially lighter
nucleus has become appreciably smaller, indicating that
there has been a transfer of nucleons from the lighter to the heavier ion. 

An interesting quantum mechanical aspect of a collision of this type is that some of the
occupied single-particle wave functions may have
nonvanishing values in both fragments following the collision. In this case, the expectation value of the number
of nucleons in either outgoing fragment
may not be an integer. Indeed, for the collision shown in Fig.~\ref{fig:complexshapes}, we find that approximately
2.4 neutrons and 3.8 protons have been transferred
from the lighter to the heavier nucleus. This reflects the fact that the many-body wave function can contain a superposition of
configurations corresponding to different integer
numbers of transferred nucleons. In this case,
the two outgoing fragments remain quantum
mechanically entangled even after spatial
separation. The probability distributions of the
numbers of neutrons and protons transferred during
the collision are of particular experimental
interest, as they are closely related to the
isotopic yields of the reaction~\cite{Simenel:2010}.

As in the case of the static calculations discussed
above, these simulations provide access to a variety of physically interesting
quantities. Among these are the numbers of neutrons
and protons transferred between the nuclei, the
duration of contact between the two nuclear matter
distributions, the scattering angles of the outgoing
fragments, their excitation energies, and the
dissipation of the initial relative kinetic energy.
Furthermore, by systematically performing such
calculations for different collision energies and
impact parameters, one can investigate the conditions
under which nuclear fusion occurs and estimate
fusion and nucleon transfer cross sections.
The calculations presented here thus constitute
only a small illustration of the kinds of nuclear
dynamics accessible within time-dependent
Hartree-Fock theory.

\section{Moving Beyond Hartree Fock}\label{sec:beyondHF}

Hartree-Fock theory is capable of describing many important features of nuclear systems with a relatively accessible computational complexity. However, HF theory is fundamentally restricted by the
assumption that the many-body wave function can
be represented by a single Slater determinant.
We will now consider two particularly interesting
examples of nuclear phenomena whose microscopic
description requires us to relax this assumption:
nuclear fission and compound nucleus formation. In fission, the pairing interaction permits the redistribution of single-particle
occupations as the nucleus deforms, while in compound
nucleus formation, the many-body wave
function dynamically evolves into a coherent superposition
of a very large number of Slater determinants. Both are experimentally important nuclear phenomena
whose microscopic description presents significant
difficulties within Hartree-Fock theory alone.

The Hartree-Fock calculations
presented thus far can be performed on a modern
desktop computer equipped with a GPU. In the discussion that follows, many of the calculations push the limits of
the capabilities of the world's largest
supercomputers. The incorporation of the pairing interaction thus necessitates a huge leap in computational complexity. Nevertheless, the two models' theoretical
foundations are closely related.

\subsection{Fermionic Superfluidity and the Pairing Interaction}
One important effect neglected in the Hartree-Fock
mean field treatment of nuclei is the pairing interaction.
In many open-shell nuclei, including the actinides that undergo nuclear fission, short-range attractive interactions between nucleons near the Fermi
level give rise to collective quantum mechanical
behavior which is characteristic of a qualitatively
different state of matter---a fermionic
superfluid~\cite{ring2004nuclear}. 

A defining feature of a fermionic superfluid is the existence of a complex-valued order parameter
which characterizes the degree of coordinated quantum mechanical behavior of the system. Other examples of fermionic
superfluids include the electrons in a superconductor,
ultracold atomic Fermi gases, liquid helium-3, and
neutron matter in the inner crust of neutron stars.
Superfluids support a variety of fascinating physical phenomena, including nondissipative superfluid currents,
Josephson tunneling, amplitude oscillations of the order
parameter (Higgs mode), quantized vortices, Abrikosov
vortex lattices in type-II superconductors, quantum
turbulence, and the superfluid vortex dynamics thought
to underlie pulsar glitches in neutron stars~\cite{Bulgac:2019PSS}.

One year after the formulation of the BCS theory of superconductivity~\cite{Bardeen:1957}, Bohr, Mottelson, and
Pines~\cite{Bohr:1958} noted that the lowest energy intrinsic excitations of many heavy even-even nuclei occurred at
energies of approximately 1 MeV above the ground state, whereas no comparable
energy gap was observed in many odd-mass nuclei.
They suggested that this observation could be explained
by a pairing mechanism analogous to that responsible
for superconductivity, in which attractive interactions
between nucleons give rise to the formation of Cooper
pairs. The nucleus can then be thought of, roughly
speaking, as a condensate of such pairs. The
incorporation of pairing correlations is important for
describing a wide variety of nuclear properties,
including the aforementioned excitation energy gap,
nuclear level densities, odd-even staggering of binding
energies, moments of inertia, and nuclear deformations~\cite{ring2004nuclear}. Furthermore, the pairing
interaction has dramatic consequences for nuclear
dynamics.

\subsection{The BCS Theory of Fermionic Superfluidity}

It was first observed by Cooper in 1956~\cite{Cooper:1956} that short-range attractive interactions between particles near the Fermi surface lead to the formation of two particle bound states, now called Cooper pairs, whose quantum state is a superposition over the time-reversed orbitals available

\begin{gather}
    \vert\Psi_\text{Cooper Pair}\rangle=\mathcal{N}\sum_k\vert k,\bar{k}\rangle,
\end{gather}
where $\mathcal{N}$ is the normalization, and $\vert k,\bar{k}\rangle$ is a shorthand for the two-particle state in which one particle has quantum numbers $k$, and the other has the quantum numbers associated with the time-reversal of that state, $\bar{k}$. This formula assumes for simplicity that all the
single-particle states have the same energy and that
the pairing interaction matrix elements between
the pair configurations are equal. One can motivate the pairing of time-reversed
single-particle states $k$ and $\bar{k}$ by noting that their orbitals
have identical spatial probability densities, and
therefore substantial spatial overlap, making such
pairs particularly favorable in the presence of a
short-range attractive interaction.  When this idealized system contains $2N$ particles, the ground state is a condensate of such Cooper pairs. 

It is thus the tendency of the pairing interaction to spread out particles in quantum superposition over all available states equally in the case of energetically degenerate levels. By contrast, in the pure Hartree-Fock framework, the tendency is for particles to arrange in the lowest energy single particle states of the Hamiltonian, thereby forming a sharp Fermi surface. Accounting for the competition between these two effects leads one to the BCS many-body wave function~\cite{Bardeen:1957,ring2004nuclear}

\begin{gather}
\vert BCS\rangle=\prod_k\left(u_k\vert0\rangle_{k,\bar{k}}+v_k\vert k,\bar{k}\rangle\right),
\end{gather}
where the product runs over distinct pairs of time-reversed orbitals.

One should understand the structure of the BCS wave function as follows. For every two particle subsystem consisting of time-reversed orbitals, the many-body system is treated as an independent two-state system in which the pair of single-particle states $(k,\bar{k})$ is either occupied, with amplitude $v_k$, or unoccupied, with amplitude $u_k$. These subsystems are then multiplied together, meaning that the different two-particle subsystems are not correlated in this ansatz. Thus, for a system with $N$ such pairs of time-reversed orbitals, the BCS many-body wave function consists of a superposition of $2^N$ simpler many-body states, consisting of all possible combinations of occupied and unoccupied two-particle subspaces. As each term in that exponential sum is a Slater determinant, we see that the BCS wave function can describe a qualitatively more complex quantum system than a single Slater determinant can. Furthermore, since each two-particle subsystem is an independent two-state quantum system, it follows immediately that

\begin{gather}
    \vert u_k\vert^2+\vert v_k\vert^2=1.\label{eq:bcsnormalization}
\end{gather}

From this we can infer that if each two particle time-reversed subspace can be either occupied or unoccupied, the wave functions in this expansion do not necessarily contain the same number of particles. The BCS wave function is therefore said to spontaneously break the symmetry associated with the particle number.

We are now in a position to appreciate what a
fermionic superfluid actually is. In a conventional fermionic superfluid, the relative phases between the occupied and unoccupied configurations of the various two-particle subsystems tend to align. We can characterize the degree of coherence between the two states in each superposition by introducing the quantities

\begin{gather}
\vert\psi_k\rangle=u_k\vert 0 \rangle_{k,\bar{k}}+v_k\vert k,\bar{k}\rangle \\
\kappa_k=v_k\cdot u_k^*\\
\kappa=\sum_k\kappa_k.\label{eq:bcskappa}
\end{gather}

The quantity $\kappa$ is known as the anomalous density, and it should be understood as a simple order parameter distinguishing a fermionic superfluid from a normal system. For given magnitudes of the individual terms $u_k^*v_k$
in the sum, the magnitude of $\kappa$ is largest when
each complex-valued term has the same phase. In other
words, in each two-particle subspace, the two states may
exist in varying proportions, but the magnitude of $\kappa$
will be largest when the relative phases of the quantum
superpositions are aligned across the different subspaces.
This phase alignment represents a kind of coordinated
collective quantum mechanical behavior which is present
in the fermionic superfluid and which is absent in the
single Slater determinant states of Hartree-Fock theory.
It is in systems possessing such a nonzero superfluid order
parameter that one observes the rich set of physical
phenomena indicated in the previous section.

It is perhaps not hard to imagine that a quantum system which is in such an exponentially large and coordinated quantum superposition, where the relative phases are aligned across the different two-particle subspaces, might exhibit qualitatively different properties when compared to quantum matter which is well described by a simple Slater determinant wave function. That many atomic nuclei are well described by such a
superfluid picture is itself a rather surprising fact, and their dynamics can differ substantially from
the predictions of TDHF theory.  Indeed, without nuclear superfluidity, the radioactive decay process of nuclear fission would be dramatically suppressed. 

We now turn to Hartree-Fock-Bogoliubov theory, an extension of Hartree-Fock theory which allows one to describe self-consistently the evolution of both
the nuclear mean field and the superfluid order
parameter in space and time.

\subsection{The Hartree-Fock-Bogoliubov Equations}

In the presence of the pairing interaction, the
Hartree-Fock equations are replaced by a somewhat richer system of coupled nonlinear Schr\"odinger
equations~\cite{ring2004nuclear,bulgacLISE},

\begin{gather}
    \begin{pmatrix} \hat{h}-\mu & \hat{\Delta} \\ \hat{\Delta}^\dagger & -\hat{h}^*+\mu
    \end{pmatrix}
    \begin{pmatrix}
        u_k \\ v_k
    \end{pmatrix} = 
    E_k
    \begin{pmatrix}
        u_k \\ v_k
    \end{pmatrix},
\end{gather}
where $\hat{h}$ is the single-particle Hamiltonian
introduced in Eq.~\eqref{eq:spham}, $\mu$ is the chemical potential,
and $\hat{\Delta}$ is a new potential, known as the
pairing field. Here  $u_k$ stands for $u_k(x)$ and $v_k$ stands for $v_k(x)$, where $x$ is a shorthand denoting both the spatial and
spin coordinates of a particle, see Eq.~\eqref{eq:psix}, and we have suppressed
the neutron and proton indices for simplicity.
These equations and their time-dependent counterparts
are known as the Hartree-Fock-Bogoliubov (HFB) equations,
or, in the context of nuclear density functional theory
with a local pairing field, the superfluid local density
approximation (SLDA) equations. The distinction between
the two is primarily technical for the purposes of
the present discussion, and their time dependent extensions are referred to as TDHFB and TDSLDA respectively~\cite{Bulgac:2013a}. Note that in the absence of
the pairing field, the equations decouple into two
redundant copies of the Hartree-Fock equations, one
of which is complex conjugated and has its energy
spectrum inverted~\cite{Bulgac:1980}.

The role played by the single-particle wave functions
in Hartree-Fock theory is now played by the single quasiparticle
wave functions, $(u_k(x),v_k(x))^T$. In particular, the
$v_k^*(x)$ components play a role analogous to that of
the ordinary single-particle wave functions of
Hartree-Fock theory, as can be seen from the expression
for the one-body density matrix,

\begin{gather}
    n(x,y)=\sum_k v_k^*(x)v_k(y),
\end{gather}
which the reader should compare with the corresponding
expression given above for Hartree-Fock theory, see Eq.~\eqref{eq:densmat}. Note that in this section, the sum over $k$ runs over the positive-quasiparticle-energy states only. There is, however, a crucial difference, in that the normalization condition for the quasiparticle wave
functions is given by

\begin{gather}
    \int dx\,\left(|u_k(x)|^2+|v_k(x)|^2\right)=1,
\end{gather}
which is the coordinate-space analog of the normalization
condition encountered in our discussion of BCS theory, see Eq.~\eqref{eq:bcsnormalization}. Consequently, the $v_k(x)$ components need not
individually be normalized to unity,

\begin{gather}
    0\leq\int dx\,|v_k(x)|^2\leq 1.
\end{gather}
These new single quasiparticle wave functions therefore contain information
not only about the spatial structure of the
single-particle states, as we had in Hartree-Fock theory, but also about the average number of particles occupying those states. Recall from our discussion of BCS theory that the
effect of the pairing interaction is to redistribute
particles among the available single-particle states
in the vicinity of the Fermi energy. Thus, rather than
the sharp distinction between occupied and unoccupied
states encountered in Hartree-Fock theory, one obtains
a diffuse Fermi surface, analogous to what one sees in the case of a Fermi gas at finite temperature.

Another important quantity which can be constructed
from the quasiparticle wave functions is the local
anomalous density,

\begin{gather}
    \kappa(\mathbf{r})=
    \sum_k v_{k,\downarrow}^*(\mathbf{r})
           u_{k,\uparrow}(\mathbf{r}),
\end{gather}
which is the same order parameter for fermionic superfluidity, $\kappa$, introduced in our
discussion of BCS theory in Eq.~\eqref{eq:bcskappa}, although it has here been promoted to a
complex-valued function of space and time. In the case of the
nuclear energy density functional introduced above, and in the simplest case of volume pairing,
the pairing field is proportional to the anomalous
density~\cite{bulgacLISE},

\begin{gather}
    \Delta(\mathbf{r})=
    -g_\mathrm{eff}(
    \mathbf{r})\kappa(\mathbf{r}),
\end{gather}
where $g_\mathrm{eff}(\mathbf{r})$ is the effective coupling constant. $\Delta(\mathbf{r})$ is therefore also determined self-consistently
from the quasiparticle wave functions, in much the
same manner as the other potentials entering the
equations of motion.

A particularly important feature of the time-dependent HFB/SLDA
theory, which is relevant for the treatment of fermionic superfluids where $\kappa(\mathbf{r})\neq0$, is that the off-diagonal terms $\hat{\Delta}$ in the HFB equations become nonzero, and the single-particle occupation
probabilities $\int dx\vert v_k(x)\vert^2$ thus become additional dynamical variables in the problem. 
In time-dependent Hartree-Fock theory, the
occupied single-particle wave functions can undergo
quite complicated dynamics, but the number of particles in each single particle state remains
unchanged. By contrast, in the presence of the pairing interaction, 
particles can be redistributed among the single-particle
states during the evolution of the system, which can allow superfluid systems to exhibit qualitatively different behavior from similarly prepared normal systems, as we shall discuss below in the case of nuclear fission. Furthermore, the
occupation probabilities themselves can exhibit
nontrivial dynamics, as has been demonstrated in
microscopic simulations of nuclear fission~\cite{bulgacComplexity,Bulgac:2023a} and
quantum turbulence in fermionic superfluids~\cite{bulgacturb}.

It is interesting to contrast the superfluid order
parameter of a fermionic system with that of a
Bose-Einstein condensate. In the latter case, the
number density is given directly by the magnitude
squared of the order parameter, $\psi(\mathbf{r})$, see Eq.~\eqref{eq:GPEOP}.
In a fermionic superfluid, however, the number density $n(\mathbf{r})$
and the anomalous density $\kappa(\mathbf{r})$ contain different information
about the quantum state of the system. It is possible
for two fermionic systems to have identical spatial
distributions of matter $n(\mathbf{r})$, and yet for one to be a
superfluid ($\kappa\neq0$) and the other to be in a normal state ($\kappa=0$)~\cite{Bulgac:2019PSS}.
Furthermore, the spatial profiles of these two densities
need not closely resemble one another. The anomalous
density can, for example, remain appreciable in
regions near the nuclear surface where the number
density has already decreased substantially~\cite{Bulgac:1980,bulgacComplexity}.

The TDSLDA equations thus allow one to
describe not only the motion of the nuclear matter,
but also the evolution of the complex superfluid order
parameter throughout the nucleus and the associated
redistribution of particles among single-particle states.
We shall now consider an example
of a phenomenon in which these additional degrees
of freedom change the dynamics significantly: nuclear fission.

\subsection{Nuclear Fission}

\begin{figure*}[t]
    \centering
    \includegraphics[width=0.6\textwidth]{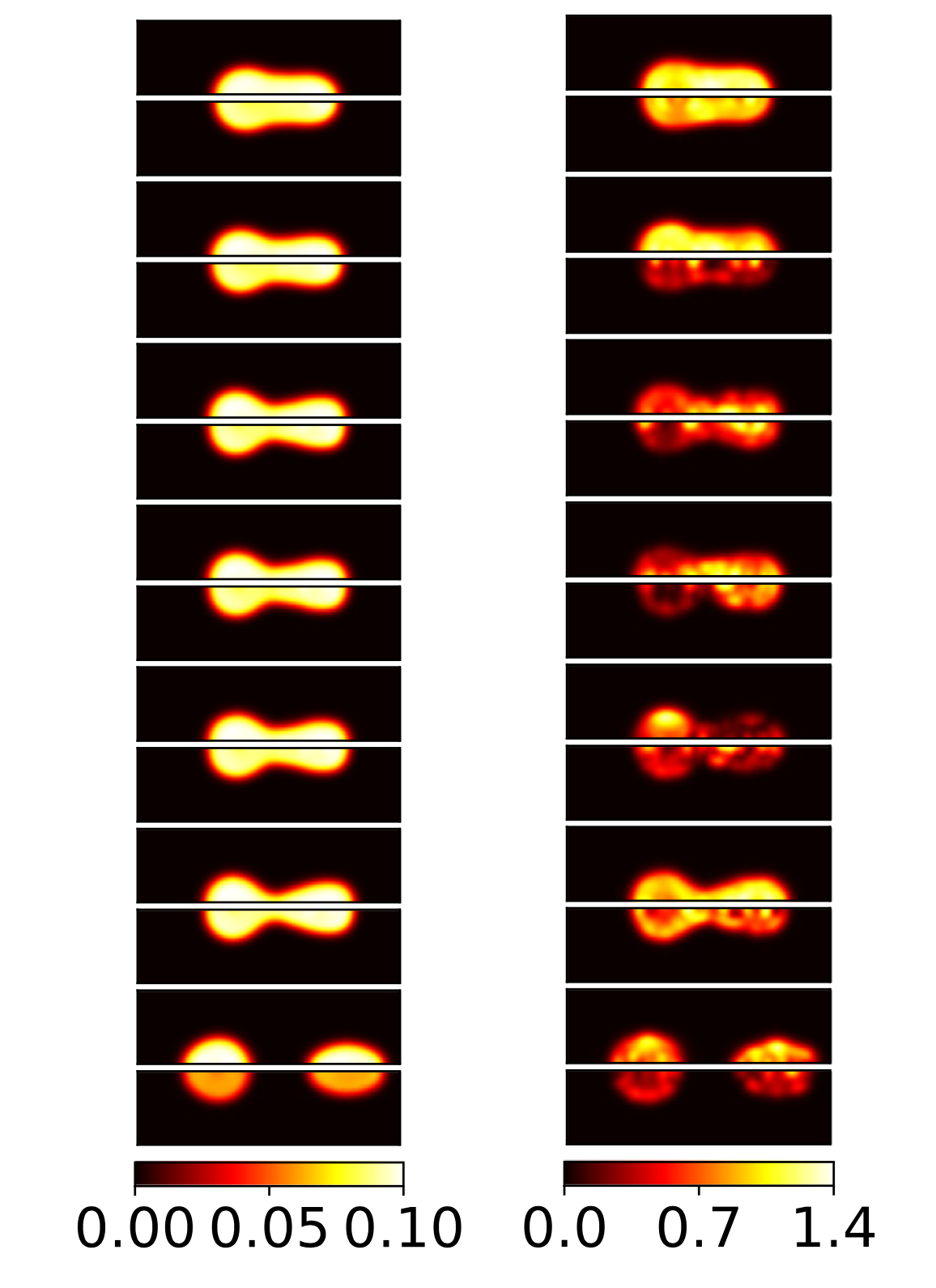}
\caption{A simulation of nuclear fission of $^{236}$U
performed within the time-dependent superfluid local
density approximation (TDSLDA), a nuclear DFT framework
which incorporates the effects of the pairing interaction
and fermionic superfluidity. Left column: the neutron
(top of each panel) and proton (bottom of each panel)
number densities, in units of fm$^{-3}$.
Right column: the corresponding magnitudes of the neutron
and proton pairing fields, in units of MeV.
Successive frames are separated by approximately
500 fm/$c$. Note the pronounced spatial and temporal
variations in the pairing fields throughout the fission
process. Reproduced from Fig.~4 of Ref.~\cite{Bulgac:2023a},
available under the Creative Commons Attribution 4.0
International license (CC BY 4.0).}
    \label{fig:fission}
\end{figure*}

Nuclear fission is a crucially important example of large-amplitude collective motion where superfluidity plays a key role. In fission, a heavy nucleus undergoes a progressive
elongation until the Coulomb repulsion between the protons
overcomes the nuclear surface tension, and the nucleus
separates into two smaller nuclei~\cite{Bohr:1939,Schunck:2016}. By 1953, Hill and Wheeler~\cite{Hill:1953} recognized
that a microscopic description of such large nuclear
deformations requires a mechanism through which the
single-particle occupation numbers can be redistributed.
As the nucleus deforms, the energies of some of the
occupied single-particle states increase considerably,
and in the absence of a mechanism for redistributing
particles among the available states, nuclear matter
becomes artificially very stiff with respect to such
deformations. Indeed, microscopic simulations of
nuclear fission within time-dependent Hartree-Fock
theory alone require either an unusually large amount of
energy to be imparted to the nucleus or an artificially
large initial deformation~\cite{Goddard:2015,Goddard:2016}.
It was recognized by Bertsch in the 1980's
~\cite{Bertsch:1980,Bertsch:1987,Barranco:1990,Barranco:1988,Bertsch:1997} that the pairing interaction
provides an effective mechanism for
redistributing the single-particle occupations as
the nucleus deforms.

The first microscopic description within TDHFB/TDSLDA of the large amplitude collective motion of the nucleus during the fission process was undertaken by Bulgac and
collaborators in 2016~\cite{Bulgac:2016}.
Starting from a highly deformed configuration of the actinide nucleus 
$^{240}$Pu, where the Coulomb and surface energies of the deformed system are very nearly balanced, these calculations describe the
progressive elongation of the nucleus, the formation
and subsequent rupture of a neck connecting the
emerging fission fragments, and the separation of
the two fragments under their mutual Coulomb
repulsion. The inclusion of superfluidity in the equations of
motion makes possible a microscopic description of
a nuclear phenomenon which may be inaccessible within Hartree-Fock theory alone.

One of the particularly interesting results of these
investigations was that the evolution of the nucleus
up to the point when the neck ruptures proceeds much more slowly than had previously been anticipated. As the
nucleus deforms, the energy released by the decrease
in its collective potential energy is predominantly
converted into internal excitation energy, effectively heating the nucleus up, rather than
into kinetic energy associated with its collective
motion~\cite{Bulgac:2016,Bulgac:2019c}. The nuclear shape dynamics are therefore highly
dissipative, despite the absence of any explicitly
dissipative terms in the microscopic equations of
motion, somewhat analogously to what we observed
above in the case of the giant dipole resonance.
The pairing interaction facilitates the redistribution
of nucleons among the single-particle states and thus
plays an important role in the transfer of energy
from the collective motion to the internal degrees
of freedom of the nucleus. As the nucleus has a substantial internal excitation energy by the time the neck ruptures, the two
fission fragments subsequently inherit that excitation energy, and it is the subsequent relaxation of the fission fragments towards their ground states that gives
rise to the emission of neutrons and gamma rays which are characteristic byproducts of the fission process.
The resulting neutron-rich fission fragments may subsequently
undergo a series of beta decays as well.

Representative snapshots from a simulation of nuclear
fission performed within TDSLDA are shown in Fig.~\ref{fig:fission}.
In addition to the evolution of the neutron and
proton number densities, we show the magnitudes of
the corresponding neutron and proton pairing fields.
Note the complex spatial and temporal
behavior of the pairing fields as the nucleus deforms.
Their magnitudes can become suppressed
in certain regions of the nucleus and subsequently
recover. Although not shown here, the phases of the
pairing fields likewise exhibit nontrivial spatial
and temporal variations during the fission
process~\cite{Bulgac:2019c}. It is thus apparent
that the description of nuclear fission within TDSLDA
involves far richer quantum dynamics than
might be inferred from an examination of the nuclear
matter distributions alone.

Furthermore, calculations within SLDA and TDSLDA
can be vastly more computationally demanding than the
Hartree-Fock calculations considered in the earlier
sections of this paper. A recent investigation of the
emission of neutrons during the rupture of the nuclear
neck~\cite{abdurrahman2024neck} required the repeated
diagonalization of Hermitian matrices of dimensions
$1.1\times10^6$ by $1.1\times10^6$, which is equivalent to the simultaneous
solution of more than 4.4 million coupled nonlinear
partial differential equations in three spatial dimensions.
These calculations employed 27,648 GPUs simultaneously,
utilizing the entirety of the Summit supercomputer in
2022.

\subsection{The Enhanced Generator Coordinate Method}

Another way of moving beyond Hartree-Fock theory is to express the
many-body wave function as a superposition of
Slater determinants. In the case of nuclear
dynamics, one particularly interesting possibility
is to construct such a superposition from the
many-body wave functions generated in a series
of time-dependent Hartree-Fock calculations.
This is the basic idea underlying the enhanced
generator coordinate method (eGCM)~\cite{Kafker2026eGCM,bulgac2025criticalassessmentcurrentimplementations}.

\begin{figure*}[t]
    \centering
    \includegraphics[width=0.4\textwidth]{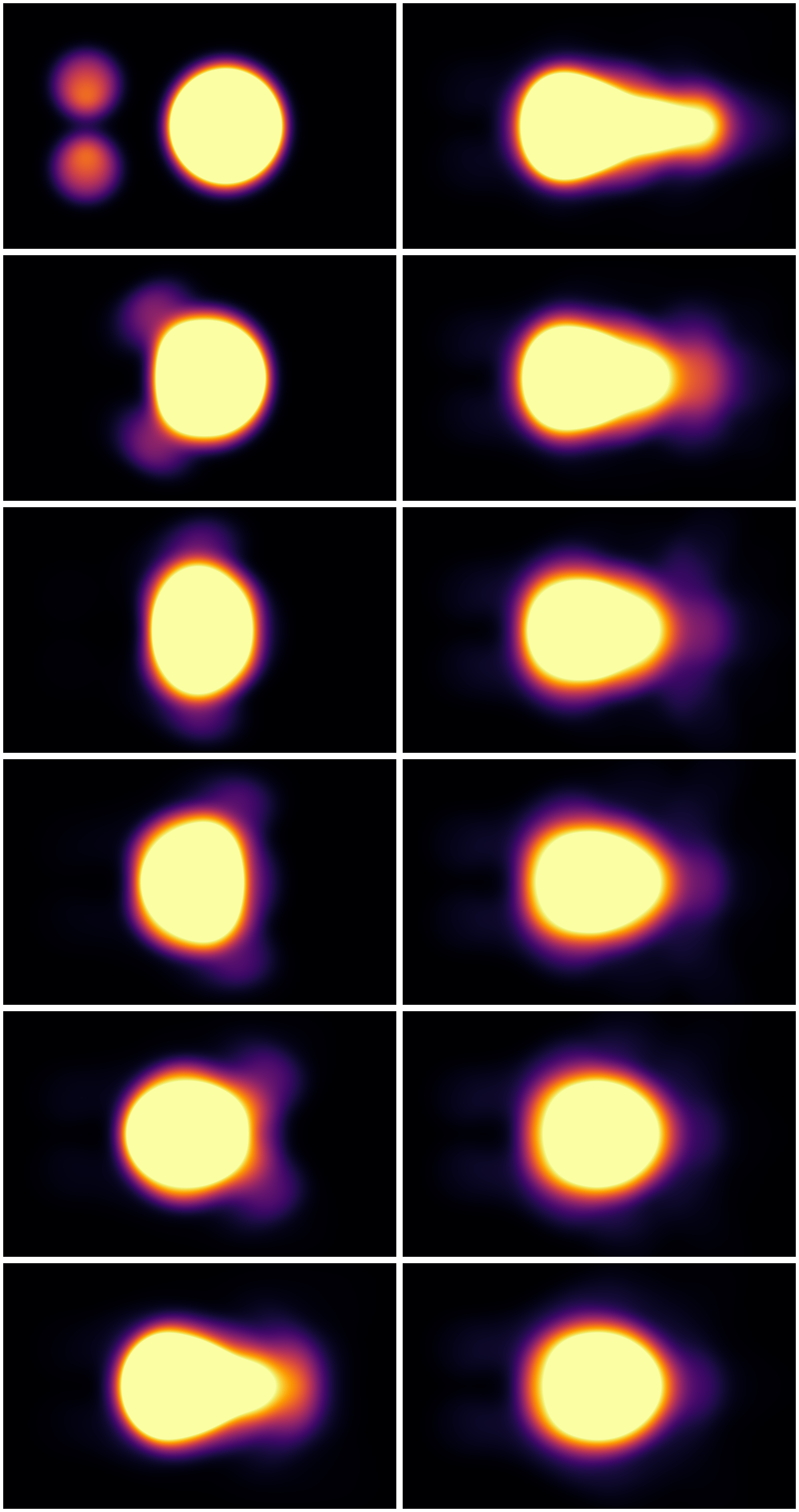}
    \caption{Time dependence of the number density during
the process of compound nucleus formation obtained
within eGCM. The initial state is a superposition
of 152 Slater determinants, corresponding to physically
separated configurations of $^{48}$Ca and $^{208}$Pb,
arranged with azimuthal symmetry around the collision
axis and thus forming a ring shape. By the final time,
the system has evolved such that the many-body wave
function is a superposition of tens of thousands of
Slater determinants. Although each of the underlying
TDHF trajectories forms a compact system and then
separates, the compound nucleus formed in eGCM is
extremely long-lived, arising from constructive
quantum interference among configurations corresponding to
the nucleons being concentrated in the center of the
box, and destructive interference among outgoing
configurations. The compound nucleus forms a pronounced
nose before its shape settles down. This illustrates
the dynamical formation of a long-lived, highly excited
compound nucleus from an initially far-from-equilibrium
state in a realistic, isolated three-dimensional
quantum many-body system. This figure was adapted
from the supplemental material of Ref.~\cite{Kafker2026eGCM}.\label{fig:egcm}}
\end{figure*}

In eGCM, the rather unusual ansatz for the many-body wave function is

\begin{gather}
    \vert \Psi(t)\rangle_\textrm{eGCM} = \sum_{\tau,b} f(t\vert\tau,b)\vert \Phi(\tau,b)\rangle,\label{eq:egcmwf}
\end{gather}
where $\vert\Phi(\tau,b)\rangle$ represents a Slater determinant wave function produced from a TDHF collision simulation with impact parameter $b$ and evaluated at time $\tau$. The coefficients $f(t\vert\tau,b)$ represent the quantum mechanical expansion amplitudes in this basis of Slater determinants. The Slater determinants $\vert\Phi(\tau,b)\rangle$ do not form an orthogonal set, and so the expansion amplitudes are obtained by solving the Schr\"{o}dinger equation in a non-orthogonal basis,

\begin{gather}
    \sum_{\tau',b'}\langle\Phi(\tau,b)\vert\hat{H}\vert\Phi(\tau',b')\rangle f(\tau',b')=\\\nonumber
    E\sum_{\tau',b'}\langle\Phi(\tau,b)\vert\Phi(\tau',b')\rangle f(\tau',b'),
\end{gather}
commonly referred to as the Hill-Wheeler equations~\cite{griffinwheeler,ring2004nuclear}. The time-dependent solution can then be constructed
as a superposition of the resulting eigenstates,
each evolving with its corresponding phase factor
$e^{-iEt/\hbar}$.

A distinctive feature of this ansatz that
the many-body wave function at time $t$ can contain
contributions from the entire history of each of
the underlying mean-field trajectories, including
configurations at times $\tau>t$. In this sense,
eGCM bears an interesting resemblance to the path
integral formulation of quantum mechanics~\cite{bulgac2025criticalassessmentcurrentimplementations}. Just
as the path integral constructs quantum mechanical
amplitudes by summing over classical paths, eGCM
constructs the many-body wave function through a
coherent superposition of configurations sampled
along a collection of mean-field trajectories.
Alternatively, one can think of eGCM as a
configuration interaction calculation in a basis
generated through a series of time-dependent
mean-field calculations.

\subsection{Compound Nucleus Formation}

It is precisely this ansatz in Eq.~\eqref{eq:egcmwf} for the many-body
wave function which was recently demonstrated
to lead to a qualitative departure from the
predictions of time-dependent Hartree-Fock
theory: the formation of a long-lived compound
nucleus, even though all of the underlying
TDHF collision trajectories $\vert\Phi(\tau,b)\rangle$ eventually result
in the separation of the two ions~\cite{Kafker2026eGCM}.

The compound nucleus is a particularly interesting
object from the perspective of quantum many-body
physics. Two initially distinct nuclei collide
and form a highly excited composite system which
can persist for times considerably longer than
the characteristic timescale of the initial
collision, and whose subsequent behavior is
expected to be largely independent of the details
of its formation~\cite{Fermi2:1934,Bohr:1936}.

Representative snapshots of the number density
during the formation of such a system are shown
in Fig.~\ref{fig:egcm}, adapted from the Supplemental Material of Ref.~\cite{Kafker2026eGCM}. The initial many-body
wave function is constructed as a superposition
of 152 Slater determinants corresponding to
spatially separated configurations of $^{48}$Ca
and $^{208}$Pb, and arranged with azimuthal symmetry around the collision axis and thus forming a ring shape. Under the time evolution, the
many-body wave function develops into a
superposition of tens of thousands of Slater
determinants as the two nuclei merge, exhibit transient shape dynamics, and then settle down to a very long-lived, slightly deformed configuration. The emergence of the compound
nucleus can be understood as the result of constructive
quantum interference among configurations in
which the nucleons are concentrated in the center
of the simulation volume, and destructive
interference among the outgoing configurations.

The computational demands of this calculation are
immense. The evaluation of the matrix
elements between tens of thousands of Slater
determinants required calculations on up to 56,000
AMD GPUs on the exascale supercomputer Frontier
~\cite{Kafker2026eGCM}. It is interesting to
contrast this with the calculations presented in
the earlier sections of this paper, which were
performed on a single GPU. In both cases, however,
the basic objects being manipulated numerically
are the single-particle wave functions introduced
at the beginning of this paper.

It is particularly remarkable that a qualitatively
new physical phenomenon emerges from the coherent
superposition of mean-field configurations,
despite its absence from every individual
mean-field trajectory entering the calculation.
Whereas the first microscopic time-dependent
calculations of nuclear fission within TDSLDA
are now approximately a decade old, this
application of eGCM~\cite{Kafker2026eGCM} has only recently become
computationally feasible, and may represent
an interesting new direction in the microscopic
description of nuclear dynamics.

\section{Conclusion}

In this paper, we have introduced some of the basic
techniques for the theoretical and computational study
of interacting quantum many-body systems. Beginning
with the relatively simple example of the dynamics of
a soliton in a one-dimensional Bose-Einstein condensate,
we developed the basic ideas underlying self-consistent
mean field theories before turning our attention to the
structure and dynamics of atomic nuclei. A systematic
survey of more than three thousand nuclei within
Hartree-Fock theory revealed interesting variations
in the convergence properties of the self-consistent
equations across the nuclear chart. We then illustrated
some of the rich nuclear dynamics accessible within
time-dependent Hartree-Fock theory through simulations
of the giant dipole resonance and low-energy heavy
ion collisions.

We considered two
extensions of Hartree-Fock theory which allow for the
description of qualitatively new nuclear phenomena.
We introduced the physics of fermionic superfluidity
and discussed the crucial role of the pairing interaction
in nuclear fission, before concluding with a discussion
of the enhanced generator coordinate method and its
recent application to the microscopic description of
compound nucleus formation. Although the computational
demands of the examples considered in this paper range
from calculations readily performed on a personal
computer to calculations utilizing some of the world's
largest supercomputers, the underlying theoretical
ideas are closely related. We hope that this paper
provides the interested reader both with a starting
point for undertaking their own journey through this vast landscape with an appreciation of the richness of the physics
accessible within modern quantum many-body theory.

\begin{acknowledgments}
M.K. acknowledges financial support from the U.S. Department
of Energy, National Nuclear Security Administration, through
the Center for Excellence in Nuclear Training and
University-Based Research (CENTAUR), under Award Nos.\
DE-NA0003841 and DE-NA0004150.
\end{acknowledgments}

\bibliography{nuclear_dft_refs}

@article{abdurrahman2024neck,
  author = {Abdurrahman, I. and Kafker, M. and Bulgac, A. and Stetcu, I.},
  title = {Neck Rupture and Scission Neutrons in Nuclear Fission},
  journal = {Phys. Rev. Lett.},
  year = {2024},
  volume = {132},
  number = {24},
  pages = {242501},
  publisher = {American Physical Society},
  doi = {10.1103/PhysRevLett.132.242501},
  url = {https://link.aps.org/doi/10.1103/PhysRevLett.132.242501},
  eprint = {2307.13132},
  archiveprefix = {arXiv},
  primaryclass = {nucl-th},
  month = {Jun},
}

@article{Bardeen:1957,
  author = {Bardeen, J. and Cooper, L. N. and Schrieffer, J. R.},
  title = {Theory of Superconductivity},
  journal = {Phys. Rev.},
  year = {1957},
  volume = {108},
  number = {5},
  pages = {1175},
  publisher = {American Physical Society},
  doi = {10.1103/PhysRev.108.1175},
  url = {https://link.aps.org/doi/10.1103/PhysRev.108.1175},
  month = {Dec},
}

@article{Barranco:1988,
  author = {Barranco, F. and Broglia, R. A. and Bertsch, G. F.},
  title = {Exotic radioactivity as a superfluid tunneling phenomenon},
  journal = {Phys. Rev. Lett.},
  year = {1988},
  volume = {60},
  pages = {507--510},
  publisher = {American Physical Society},
  doi = {10.1103/PhysRevLett.60.507},
}

@article{Barranco:1990,
  author = {Barranco, F. and Bertsch, G.F. and Broglia, R.A. and Vigezzi, E.},
  title = {{Large-amplitude motion in superfluid Fermi droplets}},
  journal = {Nucl. Phys. A},
  year = {1990},
  volume = {512},
  pages = {253},
  doi = {10.1016/0375-9474(90)93232-U},
  url = {http://www.sciencedirect.com/science/article/pii/037594749093232U},
}

@article{Bender:2003,
  author = {Bender, M. and Heenen, P.-H. and Reinhard, P.-G.},
  title = {Self-consistent mean-field models for nuclear structure},
  journal = {Rev. Mod. Phys.},
  year = {2003},
  volume = {75},
  pages = {121},
  publisher = {American Physical Society},
  doi = {10.1103/RevModPhys.75.121},
}

@article{Bertsch:1980,
  author = {Bertsch, G.},
  title = {The nuclear density of states in the space of nuclear shapes},
  journal = {Phys. Lett. B},
  year = {1980},
  volume = {95},
  pages = {157},
  doi = {10.1016/0370-2693(80)90458-X},
  url = {http://www.sciencedirect.com/science/article/pii/037026938090458X},
}

@inproceedings{Bertsch:1987,
  author = {Bertsch, G. F. and Barranco, F. and Broglia, R. A.},
  title = { },
  booktitle = {{Windsurfing the {Fermi} Sea: Proceedings of the International Conference and Symposium on Unified Concepts of Many-Body Problems}},
  pages = {33},
  crossref = {Kuo:1987},
}

@article{Bertsch:1997,
  author = {Bertsch, G. F. and Bulgac, A.},
  title = {Comment on ``Spontaneous Fission: A Kinetic Approach''},
  journal = {Phys. Rev. Lett.},
  year = {1997},
  volume = {79},
  number = {18},
  pages = {3539},
  publisher = {American Physical Society},
  doi = {10.1103/PhysRevLett.79.3539},
  url = {http://link.aps.org/doi/10.1103/PhysRevLett.79.3539},
}

@article{Bohr:1936,
  author = {Bohr, N.},
  title = {{Neutron Capture and Nuclear Constitution}},
  journal = {Nature},
  year = {1936},
  volume = {137},
  pages = {344--348},
  doi = {10.1038/137344a0},
}

@article{Bohr:1939,
  author = {Bohr, N. and Wheeler, J. A.},
  title = {{The Mechanism of Nuclear Fission}},
  journal = {Phys. Rev.},
  year = {1939},
  volume = {56},
  number = {5},
  pages = {426--450},
  publisher = {American Physical Society},
  doi = {10.1103/PhysRev.56.426},
  url = {https://link.aps.org/doi/10.1103/PhysRev.56.426},
  month = {Sep},
}

@article{Bohr:1958,
  author = {Bohr, A. and Mottelson, B. R. and Pines, D.},
  title = {{Possible Analogy between the Excitation Spectra of Nuclei and Those of the Superconducting Metallic State}},
  journal = {Phys. Rev.},
  year = {1958},
  volume = {110},
  number = {4},
  pages = {936},
  publisher = {American Physical Society},
  doi = {10.1103/PhysRev.110.936},
  month = {May},
}

@article{bulgac2018minimal,
  author = {Bulgac, A. and Forbes, M. M. and Jin, S. and Navarro Perez, R. and Schunck, N.},
  title = {Minimal nuclear energy density functional},
  journal = {Phys. Rev. C},
  year = {2018},
  volume = {97},
  number = {4},
  pages = {044313},
  publisher = {American Physical Society},
  doi = {10.1103/PhysRevC.97.044313},
  url = {https://link.aps.org/doi/10.1103/PhysRevC.97.044313},
  month = {Apr},
}

@article{bulgac2025criticalassessmentcurrentimplementations,
    author        = {Bulgac, Aurel},
    title         = {Critical assessment of the current implementations of the generator coordinate method for fission and heavy-ion reactions},
    journal       = {Phys. Rev. C},
    volume        = {114},
    number        = {2},
    pages         = {024606},
    year          = {2026},
    doi           = {10.1103/2z3h-12hs},
    eprint        = {2408.02173},
    archivePrefix = {arXiv},
    primaryClass  = {nucl-th}
}

@misc{Bulgac:1980,
  author = {Bulgac, A.},
  title = {{Hartree-Fock-Bogoliubov approximation for finite systems}},
  year = {1980},
  eprint = {nucl-th/9907088},
  archiveprefix = {arXiv},
  urldate = {1999},
}

@article{Bulgac:2013,
  author = {Bulgac, A. and Forbes, M. M.},
  title = {Use of the Discrete Variable Representation Basis in Nuclear Physics},
  journal = {Phys. Rev. C},
  year = {2013},
  volume = {87},
  number = {5},
  pages = {051301(R)},
  doi = {10.1103/PhysRevC.87.051301},
  primaryclass = {nucl-th},
  month = may,
}

@article{Bulgac:2013a,
  author = {Bulgac, A.},
  title = {{Time-Dependent Density Functional Theory and the Real-Time Dynamics of Fermi Superfluids}},
  journal = {Ann. Rev. Nucl. and Part. Sci.},
  year = {2013},
  volume = {63},
  pages = {97},
  doi = {10.1146/annurev-nucl-102212-170631},
}

@article{Bulgac:2016,
  author = {Bulgac, A. and Magierski, P. and Roche, K. J. and Stetcu, I.},
  title = {{Induced Fission of $^{240}\mathrm{Pu}$ within a Real-Time Microscopic Framework}},
  journal = {Phys. Rev. Lett.},
  year = {2016},
  volume = {116},
  number = {12},
  pages = {122504},
  publisher = {American Physical Society},
  doi = {10.1103/PhysRevLett.116.122504},
  url = {https://link.aps.org/doi/10.1103/PhysRevLett.116.122504},
  month = {Mar},
}

@article{Bulgac:2019c,
  author = {Bulgac, A. and Jin, S. and Roche, K. J. and Schunck, N. and Stetcu, I.},
  title = {Fission dynamics of $^{240}\mathrm{Pu}$ from saddle to scission and beyond},
  journal = {Phys. Rev. C},
  year = {2019},
  volume = {100},
  number = {3},
  pages = {034615},
  publisher = {American Physical Society},
  doi = {10.1103/PhysRevC.100.034615},
  url = {https://link.aps.org/doi/10.1103/PhysRevC.100.034615},
  month = {Sep},
}

@article{Bulgac:2023a,
  author = {Bulgac, A. and Kafker, M. and Abdurrahman, I. and Stetcu, I.},
  title = {{Non-Markovian character and irreversibility of real-time quantum many-body dynamics}},
  journal = {Phys. Rev. C},
  year = {2024},
  volume = {109},
  number = {6},
  pages = {064617},
  publisher = {American Physical Society},
  doi = {10.1103/PhysRevC.109.064617},
  eprint = {2312.14962},
  archiveprefix = {arXiv},
  primaryclass = {nucl-th},
  month = {Jun},
}

@article{bulgacComplexity,
  author = {Bulgac, Aurel and Kafker, Matthew and Abdurrahman, Ibrahim},
  title = {Measures of complexity and entanglement in many-fermion systems},
  journal = {Phys. Rev. C},
  year = {2023},
  volume = {107},
  number = {4},
  pages = {044318},
  publisher = {American Physical Society},
  doi = {10.1103/PhysRevC.107.044318},
  url = {https://link.aps.org/doi/10.1103/PhysRevC.107.044318},
  month = {Apr},
}

@article{bulgacLISE,
  author = {Shi Jin and Kenneth J. Roche and Ionel Stetcu and Ibrahim Abdurrahman and Aurel Bulgac},
  title = {The LISE package: Solvers for static and time-dependent superfluid local density approximation equations in three dimensions},
  journal = {Computer Physics Communications},
  year = {2021},
  volume = {269},
  pages = {108130},
  doi = {10.1016/j.cpc.2021.108130},
  url = {https://www.sciencedirect.com/science/article/pii/S0010465521002423},
}

@article{bulgacturb,
  author = {Bulgac, Aurel and Kafker, Matthew and Abdurrahman, Ibrahim and Wlaz\l{}owski, Gabriel},
  title = {Quantum turbulence, superfluidity, non-Markovian dynamics, and wave function thermalization},
  journal = {Phys. Rev. Res.},
  year = {2024},
  volume = {6},
  number = {4},
  pages = {L042003},
  publisher = {American Physical Society},
  doi = {10.1103/PhysRevResearch.6.L042003},
  url = {https://link.aps.org/doi/10.1103/PhysRevResearch.6.L042003},
  eprint = {2406.00926},
  archiveprefix = {arXiv},
  month = {Oct},
}

@article{Cooper:1956,
  author = {Cooper, L. N.},
  title = {{Bound Electron Pairs in a Degenerate Fermi Gas}},
  journal = {Phys. Rev.},
  year = {1956},
  volume = {104},
  number = {4},
  pages = {1189},
  publisher = {American Physical Society},
  doi = {10.1103/PhysRev.104.1189},
  month = {Nov},
}

@article{Fermi2:1934,
  author = {Fermi, E.},
  title = {{Radioactivity Induced by Neutron Bombardment}},
  journal = {Nature},
  year = {1934},
  volume = {133},
  pages = {757},
  doi = {10.1038/133757a0},
}

@article{Goddard:2015,
  author = {Goddard, P. and Stevenson, P. and Rios, A.},
  title = {{Fission dynamics within time-dependent Hartree-Fock: Deformation-induced fission}},
  journal = {Phys. Rev. C},
  year = {2015},
  volume = {92},
  number = {5},
  pages = {054610},
  publisher = {American Physical Society},
  doi = {10.1103/PhysRevC.92.054610},
  url = {https://link.aps.org/doi/10.1103/PhysRevC.92.054610},
  month = {Nov},
}

@article{Goddard:2016,
  author = {Goddard, P. and Stevenson, P. and Rios, A.},
  title = {{Fission dynamics within time-dependent Hartree-Fock. II. Boost-induced fission}},
  journal = {Phys. Rev. C},
  year = {2016},
  volume = {93},
  number = {1},
  pages = {014620},
  publisher = {American Physical Society},
  doi = {10.1103/PhysRevC.93.014620},
  url = {https://link.aps.org/doi/10.1103/PhysRevC.93.014620},
  month = {Jan},
}

@article{griffinwheeler,
  author = {Griffin, James J. and Wheeler, John A.},
  title = {Collective Motions in Nuclei by the Method of Generator Coordinates},
  journal = {Phys. Rev.},
  year = {1957},
  volume = {108},
  number = {2},
  pages = {311--327},
  publisher = {American Physical Society},
  doi = {10.1103/PhysRev.108.311},
  url = {https://link.aps.org/doi/10.1103/PhysRev.108.311},
  month = {Oct},
}

@article{Hill:1953,
  author = {Hill, D. L. and Wheeler, J. A.},
  title = {{Nuclear Constitution and the Interpretation of Fission Phenomena}},
  journal = {Phys. Rev.},
  year = {1953},
  volume = {89},
  number = {5},
  pages = {1102},
  publisher = {American Physical Society},
  doi = {10.1103/PhysRev.89.1102},
  url = {https://link.aps.org/doi/10.1103/PhysRev.89.1102},
}

@article{Hohenberg:1964,
  author = {Hohenberg, P. and Kohn, W.},
  title = {{Inhomogeneous Electron Gas}},
  journal = {Phys. Rev.},
  year = {1964},
  volume = {136},
  number = {3B},
  pages = {B864},
  publisher = {American Physical Society},
  doi = {10.1103/PhysRev.136.B864},
  url = {https://link.aps.org/doi/10.1103/PhysRev.136.B864},
  month = {Nov},
}

@book{Kuo:1987,
  editor = {Kuo, T. T. S. and Speth, J.},
  title = {Windsurfing the {Fermi} Sea: Proceedings of the International Conference and Symposium on Unified Concepts of Many-Body Problems held at the State University of New York, Stony Brook, September 4-6, 1986 in honor of Gerry Brown's 60th birthday},
  booktitle = {Windsurfing the {Fermi} Sea: Proceedings of the International Conference and Symposium on Unified Concepts of Many-Body Problems held at the State University of New York, Stony Brook, September 4-6, 1986 in honor of Gerry Brown's 60th birthday},
  year = {1987},
  publisher = {North-Holland},
  address = {Amsterdam},
  isbn = {0444870644},
}

@article{Nakatsukasa:2016,
  author = {Nakatsukasa, Takashi and Matsuyanagi, Kenichi and Matsuo, Masayuki and Yabana, Kazuhiro},
  title = {Time-dependent density-functional description of nuclear dynamics},
  journal = {Rev. Mod. Phys.},
  year = {2016},
  volume = {88},
  number = {4},
  pages = {045004},
  publisher = {American Physical Society},
  doi = {10.1103/RevModPhys.88.045004},
  url = {https://link.aps.org/doi/10.1103/RevModPhys.88.045004},
  month = {Nov},
}

@article{Negele:1982,
  author = {Negele, J. W.},
  title = {The mean-field theory of nuclear structure and dynamics},
  journal = {Rev. Mod. Phys.},
  year = {1982},
  volume = {54},
  number = {4},
  pages = {913},
  publisher = {American Physical Society},
  doi = {10.1103/RevModPhys.54.913},
  url = {https://link.aps.org/doi/10.1103/RevModPhys.54.913},
  month = {Oct},
}

@book{Pethick:2008,
  author = {Pethick, C. J. and Smith, H.},
  title = {Bose--Einstein condensation in dilute gases},
  year = {2008},
  publisher = {Cambridge university press},
}

@book{ring2004nuclear,
  author = {Ring, P. and Schuck, P.},
  title = {{The Nuclear Many-Body Problem}},
  year = {2004},
  publisher = {Springer-Verlag},
  address = {Berlin Heidelberg New York},
  edition = {1},
  isbn = {978-3-540-21206-5},
}

@article{Schunck:2016,
  author = {Schunck, N. and Robledo, L. M.},
  title = {{Microscopic} theory of nuclear fission: a review},
  journal = {{Rep. Prog. Phys.}},
  year = {2016},
  volume = {79},
  number = {11},
  pages = {116301},
  doi = {10.1088/0034-4885/79/11/116301},
}

@book{Schunck:2019,
  author = {{N. Schunck, editor}},
  title = {{Energy Density Functional Methods for Atomic Nuclei}},
  year = {2019},
  publisher = {IOP Publishing, Bristol, UK},
  doi = {10.1088/2053-2563/aae0ed},
}

@article{Sekizawa:2013,
  author = {Sekizawa, K. and Yabana, K.},
  title = {{Time-dependent Hartree-Fock calculations for multinucleon transfer processes in ${}^{40,48}$Ca+${}^{124}$Sn, ${}^{40}$Ca+${}^{208}$Pb, and ${}^{58}$Ni+${}^{208}$Pb reactions}},
  journal = {Phys. Rev. C},
  year = {2013},
  volume = {88},
  number = {1},
  pages = {014614},
  publisher = {American Physical Society},
  doi = {10.1103/PhysRevC.88.014614},
  month = {Jul},
}

@article{Simenel:2010,
  author = {Simenel, C.},
  title = {{Particle Transfer Reactions with the Time-Dependent Hartree-Fock Theory Using a Particle Number Projection Technique}},
  journal = {Phys. Rev. Lett.},
  year = {2010},
  volume = {105},
  pages = {192701},
  publisher = {American Physical Society},
  doi = {10.1103/PhysRevLett.105.192701},
  url = {https://link.aps.org/doi/10.1103/PhysRevLett.105.192701},
}

@article{Stetcu:2011,
  author = {Stetcu, I. and Bulgac, A. and Magierski, P. and Roche, K. J.},
  title = {Isovector giant dipole resonance from the {3D} time-dependent density functional theory for superfluid nuclei},
  journal = {Phys. Rev. C},
  year = {2011},
  volume = {84},
  number = {5},
  pages = {051309},
  publisher = {American Physical Society},
  doi = {10.1103/PhysRevC.84.051309},
  url = {https://link.aps.org/doi/10.1103/PhysRevC.84.051309},
  month = {Nov},
}

@article{Tews:2022,
  author = {{I. Tews {\it et al.}}},
  title = {Nuclear Forces for Precision Nuclear Physics: A Collection of Perspectives},
  journal = {Few-Body Systems},
  year = {2022},
  volume = {63},
  number = {4},
  pages = {67},
  doi = {10.1007/s00601-022-01749-x},
  url = {https://doi.org/10.1007/s00601-022-01749-x},
  isbn = {1432-5411},
}

@article{Vautherin:1972,
  author = {Vautherin, D. and Brink, D. M.},
  title = {Hartree-Fock Calculations with Skyrme's Interaction. I. Spherical Nuclei},
  journal = {Phys. Rev. C},
  year = {1972},
  volume = {5},
  number = {3},
  pages = {626},
  publisher = {American Physical Society},
  doi = {10.1103/PhysRevC.5.626},
  url = {https://link.aps.org/doi/10.1103/PhysRevC.5.626},
  month = {Mar},
}

@article{Kafker2026eGCM,
  author  = {Kafker, Matthew and Bulgac, Aurel},
  title   = {Multinucleon Transfer Reactions and the
             Emergence and the Evolution of the
             Compound Nucleus},
  journal = {Phys. Rev. Lett.},
  volume  = {137},
  pages   = {232502},
  year    = {2026},
  doi     = {10.1103/k3xw-68xl}
}

@article{Mayer:1949,
  author = {Mayer, Maria Goeppert},
  title = {On Closed Shells in Nuclei. II},
  journal = {Phys. Rev.},
  volume = {75},
  pages = {1969},
  year = {1949},
  doi = {10.1103/PhysRev.75.1969},
}

@article{Haxel:1949,
  author = {Haxel, Otto and Jensen, J. Hans D. and Suess, Hans E.},
  title = {On the ``Magic Numbers'' in Nuclear Structure},
  journal = {Phys. Rev.},
  volume = {75},
  pages = {1766},
  year = {1949},
  doi = {10.1103/PhysRev.75.1766.2},
}

@misc{IAEA:LiveChart,
  author = {{International Atomic Energy Agency}},
  title = {{LiveChart of Nuclides}},
  howpublished = {IAEA Nuclear Data Section},
  url = {https://www-nds.iaea.org/relnsd/vcharthtml/VChartHTML.html},
  note = {Accessed November 2026},
}

@article{Godbey:2025,
  author = {Godbey, K. and Nunes, F. M. and
    Albertsson, M. and Cook, K. J. and Gates, J. M.
    and Hagel, K. and Hagino, K. and Kowal, M.
    and Lei, Jin and Lubian, J. and Makowski, A.
    and McGlynn, P. and Mumpower, M. R.
    and Nazarewicz, W. and Potel, G. and Pore, J. L.
    and Rangel, J. and Sekizawa, K. and Umar, A. S.},
  title = {Paths to superheavy nuclei},
  journal = {J. Phys. G: Nucl. Part. Phys.},
  volume = {52},
  number = {12},
  pages = {120501},
  year = {2025},
  doi = {10.1088/1361-6471/ae198f},
  eprint = {2510.21102},
  archivePrefix = {arXiv},
  primaryClass = {nucl-th},
}

@article{Bulgac:2019PSS,
    author = {Bulgac, Aurel},
    title = {Time-Dependent Density Functional Theory
             for Fermionic Superfluids: From Cold Atomic
             Gases to Nuclei and Neutron Stars Crust},
    journal = {Phys. Status Solidi B},
    volume = {256},
    number = {7},
    pages = {1800592},
    year = {2019},
    doi = {10.1002/pssb.201800592},
    eprint = {1904.10590},
    archivePrefix = {arXiv}
}

@book{Pitaevskii2016,
    author    = {Pitaevskii, Lev and Stringari, Sandro},
    title     = {Bose-Einstein Condensation and Superfluidity},
    publisher = {Oxford University Press},
    address   = {Oxford},
    year      = {2016},
    doi       = {10.1093/acprof:oso/9780198758884.001.0001}
}

@misc{Corbin:nedf-py,
    author = {Corbin, Ryan A.},
    title  = {{nedf-py}: A Python Package for Nuclear Density Functional Theory},
    year   = {2026},
    url    = {https://gitlab.com/corbin-physics/nedf-py},
    note   = {GitLab software repository}
}

@inproceedings{Okuta:2017,
    author    = {Okuta, Ryosuke and Unno, Yuya and Nishino, Daisuke and Hido, Shohei and Loomis, Crissman},
    title     = {{CuPy}: A {NumPy}-Compatible Library for {NVIDIA} {GPU} Calculations},
    booktitle = {Proceedings of the Workshop on Machine Learning Systems (LearningSys), NIPS},
    year      = {2017},
    url       = {http://learningsys.org/nips17/assets/papers/paper_16.pdf}
}

@article{Marek:2014,
    author  = {Marek, A. and Blum, V. and Johanni, R. and Havu, V. and Lang, B. and Auckenthaler, T. and Heinecke, A. and Bungartz, H.-J. and Lederer, H.},
    title   = {The {ELPA} library: scalable parallel eigenvalue solutions for electronic structure theory and computational science},
    journal = {Journal of Physics: Condensed Matter},
    volume  = {26},
    number  = {21},
    pages   = {213201},
    year    = {2014},
    doi     = {10.1088/0953-8984/26/21/213201}
}

@article{Rutherford:1911,
    author  = {Rutherford, Ernest},
    title   = {The Scattering of $\alpha$ and $\beta$
               Particles by Matter and the Structure
               of the Atom},
    journal = {Philosophical Magazine},
    volume  = {21},
    pages   = {669--688},
    year    = {1911},
    doi     = {10.1080/14786440508637080}
}

\end{document}